\documentclass{aa}  

\usepackage{graphicx}
\usepackage{txfonts}
\usepackage{subcaption}         
\usepackage{placeins}           
\usepackage{tikz}
\usetikzlibrary{arrows.meta,positioning,shapes.geometric}
\usetikzlibrary{trees,positioning,shapes.geometric}
\usepackage{array}
\newcolumntype{L}[1]{%
  >{\raggedright\arraybackslash}p{#1}%
}
\usepackage{booktabs}
\usepackage{xcolor}
\usetikzlibrary{backgrounds}
\usetikzlibrary{arrows.meta,decorations.pathmorphing,positioning}

\begin{document}

\title{X-rays from RR Lyrae stars}
\subtitle{The weak energetic coupling between shock and magnetic activities in the atmosphere}
   
\author{Junzhang Li\inst{1}, Mingjun Liu\inst{2}, Haonan Yang\inst{2}, Yun Wang\inst{3,4} \and He-Yang Liu\inst{2}
        }

\institute{University of Cote d'Azur, CNRS, ARTEMIS, OCA, CS F-34229, F-06304 NICE Cedex 4, France\\
        \email{juli@oca.eu}
        \and National Astronomical Observatories, Chinese Academy of Sciences, 20A Datun Road, Beijing 100101, China\\
        \email{mjliu@bao.ac.cn}
        \and Purple Mountain Observatory, Chinese Academy of Sciences, Nanjing 210023, China
        \and Department of Astronomy, University of California, Berkeley, CA 94720-3411, USA}

\date{Received XX; accepted XX}

\abstract
{}
{How does particle acceleration proceed in shock-magnetised environments? RR Lyrae stars exhibit exceptionally strong pulsational shocks compared with classical Cepheids, yet their high-energy activity remains poorly understood.}
{To address this question, we performed a 3D time-dependent MHD simulation of the global stellar atmosphere and systematically cross-matched several X-ray catalogues with RR Lyrae stars.}
{Our simulations reveal several hydrodynamic structures independent of magnetic reconnection, including localised high-temperature regions and outward-propagating shocks. Across the shock front, the magnetic field varies more smoothly than the temperature field. The high-temperature regions lie predominantly downstream of shock fronts, while the high plasma beta indicates gas-pressure dominance and weak energetic coupling between shocks and magnetic fields, including potential reconnection. We found 18 X-ray counterparts associated with 11 RR Lyrae stars. All of their X-ray spectra are well fitted by one or two \texttt{APEC} models, with no evidence of non-thermal emission or strong absorption. Their X-ray-to-bolometric luminosity ratio spans from $10^{-7}$ to $10^{-3}$, far exceeding the value expected from shocks. The $R_{\mathrm{X}}\text{--}$Rossby number relation remains consistent with that of main-sequence stars, indicating no significant contribution from shocks.}
{These observational features suggest that the X-ray emission originates in the outer stellar atmosphere and is devoid of relativistic electrons from the inner shock region. The simulations indicate shock-dominated heating but weak energetic coupling between shocks, magnetic fields, and potential reconnection. The X-rays from many RR Lyrae stars are likely powered by magnetic activity and show little association with shocks.}

\maketitle
\nolinenumbers


\section{Introduction}
\label{sec:introduction}

The interaction between shock and magnetic field is a fundamental process in astrophysical environments from interstellar medium to black hole jets, accelerating particles to produce bright high-energy emission. Compared to classical Cepheids, RR Lyrae stars exhibit far more extreme non-linear dynamics and violent shock phenomena, providing a unique opportunity to study shock-magnetic-field interactions in the local universe. 

X-rays provide a key window to probe the shock-magnetic-field interaction in the pulsating atmospheres of RR Lyrae stars. In standard main-sequence stars, X-ray emission originates from magnetic activity in the stellar corona, for instance through electron acceleration by magnetic reconnection and subsequent thermalisation in the chromosphere. On the other hand, it has long been suspected that RR Lyrae stars can shine in the X-ray sky via shock heating \citep{Bejgman1981,Andrievskii1993}. \citet{Engle2017,Fraschetti2023} reported the periodic pulsation-modulated X-ray variations in seven Cepheids, while most of them have a companion, making it difficult to distinguish the effect of stellar wind collision from the shock-magnetic-field interaction. In recent, \citet{Ilkiewicz2026} reported a plausible X-ray counterpart of RR Lyrae star, while this star has a peculiar effective temperature. Therefore, the intrinsic X-ray properties of RR Lyrae stars remain poorly understood.

Much work has been devoted to understanding the X-ray emission of pulsating variables from the shock perspective \citep[e.g.,][]{Moschou2020,Fraschetti2023}, while the role of the magnetic field is overlooked. In parallel with classical hydrodynamic models of shocks, \citet{Moschou2020} used qualitative arguments to suggest that magnetic reconnection may also be an important contributor to the X-ray emission observed from Cepheids. Furthermore, for the long-debated Blazhko effect, one proposed scenario invoked a large-scale dipolar magnetic field of kilogauss strength \citep{Shibahashi2000}. However, high-precision spectropolarimetric observations have ruled out the presence of a longitudinal magnetic field \citep{Chadid2004}, while the magnetic configuration has not been determined. Consequently, the interaction between shock and magnetic field in RR Lyrae stars is still an open question, particularly regarding X-ray properties.

In this work, we find that the X-ray emission of RR Lyrae stars is hardly correlated with their shocks, using magnetohydrodynamics (MHD) simulations and X-ray observations. The methods of simulation set-up and observation data reduction are listed in Section \ref{sec:method}.
In Section \ref{sec:simulation}, we introduce the main results of simulations. In Section \ref{sec:observations}, we report the X-ray properties of RR Lyrae stars. Main conclusions are summarised in Section \ref{sec:conclusions}. 

\section{Method and data reduction} \label{sec:method}
\subsection{Numerical method}
\label{sec:simulation_setup}

To investigate the interaction between shocks and the magnetic field in RR Lyrae atmospheres, we performed three-dimensional spherical MHD simulations using the \textsc{PLUTO} code \citep{Mignone2007,Fuksman2021}. 
The model includes a stratified atmosphere, an oblique Kamchatnov magnetic
configuration, phase-dependent photospheric forcing, and effective turbulent
viscous and magnetic transport. The adopted normalisation, initial state,
and boundary prescriptions are specified below.

\subsubsection{MHD equations}

The MHD equations are written in the normalised convention adopted by
\textsc{PLUTO}. The corresponding conversion from Gaussian cgs
units is given in Section~\ref{app:normalisation}. Tildes denoting normalised quantities are omitted below for clarity.

The governing equations are
\begin{align}
\frac{\partial\rho}{\partial t}
+\nabla\cdot(\rho\mathbf U) &=0,\\
\frac{\partial(\rho\mathbf U)}{\partial t}
+\nabla\cdot\left[
\rho\mathbf U\mathbf U+
\left(p+\frac{B^2}{2}\right)\mathbf I-\mathbf B\mathbf B
\right]
&=\rho\mathbf g+\nabla\cdot\boldsymbol{\tau},\\
\frac{\partial\mathbf B}{\partial t}
=\nabla\times
\left(\mathbf U\times\mathbf B-\eta_{\rm eff}\mathbf J\right),
\qquad
\mathbf J&=\nabla\times\mathbf B,\\
\nabla\cdot\mathbf B &=0,
\end{align}
and
\begin{equation}
\begin{aligned}
\frac{\partial E}{\partial t}
+\nabla\cdot\left[
\left(E+p+\frac{B^2}{2}\right)\mathbf U
-(\mathbf U\cdot\mathbf B)\mathbf B
\right]
={}&\rho\mathbf U\cdot\mathbf g+\nabla\cdot(\mathbf U\cdot\boldsymbol{\tau})\\
&+\nabla\cdot(\eta_{\rm eff}\mathbf J\times\mathbf B),
\end{aligned}
\end{equation}
where
\begin{equation}
E=\rho e+\frac{1}{2}\rho v^2+\frac{1}{2}B^2 .
\end{equation}

Here $\rho$, $\mathbf U$, $p$, $\mathbf B$, and $e=\frac{p}{\rho (\gamma-1)}$ are the density,
velocity, gas pressure, magnetic field, and specific internal energy,
while $\boldsymbol{\tau}$ and $\eta_{\rm eff}$ denote the effective
viscous stress and magnetic diffusivity. We adopt ideal gas set and polytropic index $\gamma=5/3$.

\subsubsection{Normalisation and initial atmosphere}
\label{app:normalisation}

The adopted normalisation is
\begin{align}
L_0&=R_\star=5R_\odot,
&
t_0&=0.36\,{\rm d},
&
\rho_0&=10^{-8}\,{\rm g\,cm^{-3}},\\
U_0&=\frac{L_0}{t_0}
\simeq1.12\times10^7\,{\rm cm\,s^{-1}},
&
p_0&=\rho_0U_0^2,\\
B_{\rm unit}&=\sqrt{4\pi\rho_0}\,U_0
=\sqrt{4\pi p_0},
&
\nu_0&=L_0U_0,
&
a_0&=\frac{U_0^2}{L_0}.
\end{align}
Here $B_{\rm unit}$ is the magnetic-field unit used to convert a
physical magnetic field in Gaussian cgs units to the normalised magnetic
field adopted in the MHD equations. Specifically,
$\widetilde{\mathbf B}=\mathbf B_{\rm cgs}/B_{\rm unit}$, $\widetilde p = p_{\mathrm{cgs}}/p_0$. With this normalisation, the reciprocal of plasma beta
\begin{equation}
\frac{1}{\beta} = \frac{B_{\rm cgs}^2/(8\pi)}{p_{\mathrm{cgs}}}
=
\frac{\widetilde B^2}{2\widetilde p},
\end{equation}
so that the explicit factor $4\pi$ in the definition of
$B_{\rm unit}$ is already absorbed into the magnetic-field variable
appearing in the MHD equations.
For an ideal gas,
\begin{equation}
T=
\frac{\mu m_{\rm H}U_0^2}{k_{\rm B}}
\frac{\widetilde p}{\widetilde\rho}.
\end{equation}
The initial atmosphere has $T=7000$~K and
\begin{equation}
\rho(r)=\rho_0\left(\frac{R_\star}{r}\right)^2 .
\label{eq:initial_density_appendix}
\end{equation}
As a sensitivity test, we also repeated the calculation with a steeper
density profile, $\rho\propto r^{-3}$. In this comparison run, the same
radial exponent was used for the density extrapolation across the inner
boundary cells, while all other forcing parameters were kept unchanged.

Rotation is initialised as
\begin{equation}
U_\phi=
\Omega r\sin\theta
\left[1+\left(\frac{r}{r_{\rm cut}}\right)^4\right]^{-1},
\end{equation}
with $\Omega=1.4\times10^{-6}\,{\rm s^{-1}}$ \citep{Preston2019} and
$r_{\rm cut}=2R_\star$; initially $U_r=U_\theta=0$.

\subsubsection{Effective turbulent transport}
\label{app:transport}

The unresolved turbulent viscosity is described by a Smagorinsky-type
closure \citep{Smagorinsky1963}:
\begin{align}
\nu_{\rm t}
&=\min\left[(C_{\rm s}\Delta)^2|S|,\nu_{\rm t,max}\right],
\qquad |S|=(2S_{ij}S_{ij})^{1/2},\\
\Delta
&=(\Delta r\,r\Delta\theta\,r\sin\theta\Delta\phi)^{1/3}.
\end{align}
Here $\nu_{\rm t}$ is the unresolved turbulent kinematic viscosity,
$C_{\rm s}$ is the dimensionless Smaginsky coefficient, and
$\nu_{\rm t,max}$ is an upper limit imposed on the turbulent viscosity.
In the present calculations, $C_{\rm s}=0.10$ and
$\nu_{\rm t,max}=10^{-3}$ in code units.
The quantity $\Delta$ is the local filter length, defined as the geometric
mean of the physical cell dimensions in the radial, polar, and azimuthal
directions. Their corresponding local lengths are
$\Delta r$, $r\Delta\theta$, and
$r\sin\theta\Delta\phi$, respectively.

The quantity $|S|$ is evaluated from a Cartesian-like strain-rate measure
constructed from the velocity gradients in the local orthonormal
$(r,\theta,\phi)$ directions. In the numerical implementation,
$U_r$, $U_\theta$, and $U_\phi$ are treated as the local physical velocity
components, and their derivatives are evaluated using centred differences
over the corresponding physical grid lengths. Thus, $S_{ij}$ in the above
compact notation is used as this local strain-rate approximation in spherical
coordinates.

The effective magnetic diffusivity is
\begin{align}
\eta_{\rm eff}&=\eta_0+\eta_{\rm t}+\eta_J,\\
\eta_{\rm t}
&=\min\left[
C_\eta L_{\rm turb}\sqrt{|\mathbf U|^2+U_{\rm A}^2},
\eta_{\rm t,max}
\right],
\qquad
U_{\rm A}=\frac{|\mathbf B|}{\sqrt{\rho}} .
\end{align}
Here $\eta_{\rm eff}$ is the total effective magnetic diffusivity,
$\eta_0$ is the background magnetic diffusivity,
$\eta_{\rm t}$ is the velocity- and Alfv\'en-speed-dependent turbulent
contribution, and $\eta_J$ is an additional current-dependent contribution.
The coefficient $C_\eta$ is dimensionless and $L_{\rm turb}$ is the adopted
characteristic turbulent length scale. The quantity
$U_{\rm A}=|\mathbf B|/\sqrt{\rho}$ is the Alfv\'en speed in the normalised
MHD units adopted here. The upper limit $\eta_{\rm t,max}$ prevents the turbulent diffusivity from
becoming excessively large in regions with high flow or Alfv\'en speeds.
The adopted values are
$\eta_0=10^{-8}$,
$C_\eta=0.01$,
$L_{\rm turb}=10^{-2}$, and
$\eta_{\rm t,max}=10^{-7}$,
all expressed in the corresponding code units.

The optional current-dependent contribution associated with magnetic reconnection is
\begin{equation}\label{eq_J_1}
\eta_J=
\begin{cases}
\displaystyle
\eta_{J,\max}
\frac{|\mathbf J|-J_{\rm crit}}{|\mathbf J|},
& |\mathbf J|>J_{\rm crit},\\[1mm]
0, & |\mathbf J|\leq J_{\rm crit},
\end{cases}
\qquad
\mathbf J=\nabla\times\mathbf B .
\end{equation}
Here $|\mathbf J|$ is the magnitude of the normalised current variable,
$J_{\rm crit}$ is the threshold above which the additional diffusivity is
activated, and $\eta_{J,\max}$ sets its maximum amplitude.
The adopted values are
$J_{\rm crit}=10^{-2}$ and
$\eta_{J,\max}=10^{-7}$ in code units.
Because $\mathbf B$ is expressed in the normalised PLUTO convention,
$\mathbf J=\nabla\times\mathbf B$ is likewise a normalised current variable.
The current-dependent term enhances magnetic diffusion
selectively in regions with strong magnetic-field gradients.

The diffusivity is isotropic,
$\eta_r=\eta_\theta=\eta_\phi=\eta_{\rm eff}$.
Accordingly, the same effective magnetic diffusivity is applied in the
radial, polar, and azimuthal directions.

\subsubsection{Oblique Kamchatnov field}

In its native Cartesian frame, the dimensionless magnetic field is
\citep{Kamchatnov1982,Pacuraru2026}
\begin{equation}
\mathbf B'=
\frac{1}{(1+r'^2)^3}
\begin{pmatrix}
2(x'z'-y')\\
2(y'z'+x')\\
2z'^{2}+1-r'^{2}
\end{pmatrix}.
\label{eq:kamchatnov_compact}
\end{equation}

Here $(x',y',z')$ are Cartesian coordinates normalised by $R_\star$,
with $r'^2=x'^2+y'^2+z'^2$.
An inclination $i=45^\circ$ is introduced through
\begin{equation}
\mathbf B(\mathbf x)
=
R_x(i)\,
\mathbf B'\!\left[R_x(-i)\mathbf x\right].
\label{eq:rotation_compact}
\end{equation}

The inclination $i=45^\circ$ is adopted as a representative oblique
configuration, avoiding the limiting cases of an aligned or perpendicular
field; it is not inferred from observations.

The field is scaled with a characteristic amplitude $B_0=400$~G.
For the Kamchatnov solution,
$|\mathbf B|=B_0(1+r'^2)^{-2}$; hence, at the photospheric inner
boundary $r'=1$, the local field strength is
$|\mathbf B(R_\star)|=B_0/4=100$~G.
This amplitude is adopted as an exploratory weak-field scale. Its local magnitude is of the same order as the
observational constraints on large-scale fields in RR~Lyrae stars, although
the complex Kamchatnov topology is not directly equivalent to a
disc-integrated longitudinal or dipolar field
\citep{Chadid2004,Kolenberg2009}.

\subsubsection{Boundary functions}

The computational domain begins at the photospheric radius,
$r_{\rm in}=R_\star$, rather than in the stellar interior. The lower
radial boundary is therefore prescribed as a simplified phase-dependent
photospheric forcing. It is not reconstructed from the light curve of a
particular RR~Lyrae star, because photometric variability does not uniquely
determine the local velocity, density, and temperature required at the
hydrodynamic boundary. The measured flux depends jointly on variations in
radius, effective temperature, opacity, and atmospheric radiative transfer.
Likewise, converting a spectroscopic radial velocity into the local gas
velocity requires assumptions about the projection factor and line-forming
region. We therefore adopt a controlled phenomenological forcing that
represents the global expansion--contraction cycle together with a short
outward acceleration, compression, and heating episode capable of launching
a shock.

The wrapped phase difference and periodic pulse are
 
\begin{align}
\Delta\phi
&=\operatorname{mod}
\left(\phi-\phi_0+\frac12,1\right)-\frac12,\\
{\cal P}(\phi;\phi_0,\sigma)
&=\exp\left[-\frac{\Delta\phi^2}{2\sigma^2}\right].
\end{align}

Here $\phi=\frac{t}{t_0}$ is the pulsation phase, $\phi_0$ is the pulse-centre phase,
and $\sigma$ controls its width. The wrapped definition ensures periodic
continuity between $\phi=1$ and $\phi=0$.

The radial-velocity function is
 
\begin{equation}
\begin{aligned}
f_U(\phi)
={}&\sin[2\pi(\phi-0.35)]
+0.35\sin[4\pi(\phi-0.475)]\\
&+1.2{\cal P}(\phi;0.60,0.03),
\end{aligned}
\end{equation}
with $-0.5\leq f_U\leq1.3$.
The fundamental term represents the basic pulsation cycle, the second
harmonic introduces an asymmetric waveform, and the narrow pulse near
$\phi=0.60$ provides the rapid outward acceleration associated with shock
launching.

The boundary variables are
 
\begin{align}
U_{r,\rm b}
&=A_U f_U(\phi),
\qquad
A_U=40\,{\rm km\,s^{-1}},\\
\rho_{\rm b}
&=\rho_{\rm ref}
\left(\frac{r_{\rm ref}}{r}\right)^2
\left[1+0.2{\cal P}(\phi;0.620,0.040)\right],\\
T_{\rm b}
&=7000\left[1+3{\cal P}(\phi;0.640,0.060)\right]\ {\rm K},\\
p_{\rm b}
&=\frac{\rho_{\rm b}k_{\rm B}T_{\rm b}}{\mu m_{\rm p}} .
\end{align}
 
Here $A_U$ is the characteristic velocity scale of the photospheric
forcing. The adopted value of $40\,{\rm km\,s^{-1}}$ is representative
of the tens-of-${\rm km\,s^{-1}}$ spectroscopic radial-velocity
variations observed in RR~Lyrae stars \citep{Sesar2012,Li2025}.
The quantities $r_{\rm ref}$ and $\rho_{\rm ref}$ are taken from the first active
radial cell adjacent to the photospheric boundary. The density in the
boundary cells is extrapolated with an $r^{-2}$ dependence and receives
a maximum $20\%$ phase-dependent enhancement. The velocity, density, and
temperature perturbations are centred at $\phi=0.600$, $0.620$, and
$0.640$, respectively, representing rapid outward acceleration followed
by compression and heating. The imposed temperature ranges from
$7000$ to $2.8\times10^4$~K.

For numerical stability, the inward radial velocity is further limited to
$-A_U=-40\,{\rm km\,s^{-1}}$, whereas the maximum outward velocity is
$1.3A_U=52\,{\rm km\,s^{-1}}$.

\subsection{Observational data reduction}
\label{sec:obs_data}

\subsubsection{Matching catalogues and procedure}

To systematically search the X-ray and Gamma-ray counterparts of RR Lyrae stars, we make extensive use of archival high energy astrophysical data from the XMM-Newton \citep[][]{Struder2001,Turner2001}, the X-ray
Telescope (XRT) on board the Neil Gehrels Swift Observatory \citep[Swift,][]{Gehrels2004}, the extended ROentgen Survey with an Imaging Telescope Array \citep[eROSITA,][]{Predehl2021} on-board the Spectrum-Roentgen-Gamma (SRG) observatory, the ROSAT \citep[][]{Trumper1984}, the Chandra X-ray Observatory \citep[CXO,][]{Weisskopf2000,Weisskopf2002}, the Gas Slit Camera \citep[GSC,][]{Mihara2011} of the Monitor of All-sky X-ray Image \citep[MAXI,][]{Matsuoka2009} on board the International Space Station (ISS), and the Large Area Telescope (LAT) on board the Fermi Gamma-ray Space Telescope \citep[Fermi,][]{Atwood2009}. In detail, this work utilise the SIMBAD astronomical database \citep[][]{Wenger2000} recorded RR Lyrae stars and the high energy data catalogued in Chandra Source Catalog, v2.1.1 \citep[CSC 2.1,][]{Evans2024}, the fourth XMM-Newton serendipitous source catalogue \citep[4XMM,][]{Webb2020}, the fifth XMM-Newton serendipitous source catalogue \citep[5XMM,][]{Webb2026}, the XMM-Newton Slew Survey Full Source Catalog, v3.1 \citep[XMMSL3,][]{Saxton2008}, the Second Swift-XRT Point Source Catalog \citep[2SXPS,][]{Evans2020}, the German eROSITA Consortium (eROSITA-DE) Data Release 1 \citep[DR1,][]{Merloni2024} and 2 \citep[DR2][]{Ramos-Ceja2026}, the Second ROSAT All-Sky Survey Point Source Catalog \citep[2RXS][]{Boller2016,Freund2022}, MAXI/GSC 7-Year High and Low Galactic Latitude Source Catalog \citep[3MAXI][]{Kawamuro2018,Hori2018}, and the LAT 14-year Source Catalog \citep[4FGL,][]{Abdollahi2020,Ballet2023}. The upper limits of X-ray flux from nearby RR Lyrae stars within 100 pc and the V* RR Lyrae were also employed. Because V* V1402 Oph is spatially coincident with a multi-wavelength source, we performed a detailed data reduction for it. The upper limits of count rates in eROSITA DR1 and DR2 \citep{Tubin-Arenas2024}, the XMM-Newton slew survey, Swift-XRT observations, and the ROSAT all-sky survey were obtained using the High-energy Light-curve Generator (HILIGT) upper limit server\footnote{HILIGT upper limit server: \url{http://xmmuls.esac.esa.int/upperlimitserver/}.}.

To study the intrinsic effect of the pulsating shock, we excluded sources in binary systems, those confused with foreground stars within the X-ray error circle, and those with an atypical effective temperature exceeding 5700-7600 K using the Gaia DR3 catalogue \citep{Clementini2023}. We broadened the temperature range by 400 K to account for possible temperature variations due to pulsation.  

\subsubsection{X-ray data analysis and spectral fitting}

After matching catalogues, we performed the spectral analysis of these X-ray counterparts with \texttt{XSPEC}v12.11.1 \citep{Arnaud1996} using the released data from XMM-Newton, eROSITA, and Swift-XRT. For XMM-Newton, data were processed with \texttt{HEASOFT} v6.28 and the XMM-Newton Science Analysis Software (SAS v17.0.0) using the latest calibration files. Source events were extracted from circular regions with radii of $30^{\prime\prime}$ centred on the optical source positions, while background events were extracted from nearby source-free circular regions with radii of $45^{\prime\prime}$. We only used data from the EPIC-pn camera. For eROSITA, we processed the released higher-level data products in eRASS DR1. For Swift-XRT, we built data products using the online data products generator. In all cases, we utilised the 0.3--10 keV, 0.2--5 keV, and 0.3--10 keV energy bands for XMM-Newton, eROSITA, and Swift-XRT data, respectively. For the XMM-Newton observations of BD+08 2605 and V* V348 Sct, we further excluded the 7.5-8.5 keV band due to significant background contamination. The extracted spectra were grouped to have a minimum of 1 count per bin for all observations, using \texttt{grppha}. Spectral fitting was performed using the Cash statistic.

In each spectral fitting, we employed one- or two-temperature \texttt{APEC} models, a \texttt{Power-law} model, and a \texttt{Blackbody} model. The metal abundance was fixed to solar, using the abundance table of \citet{Wilms2000}. The 0.3--10 keV flux of each source was derived by convolving the model with \texttt{cflux}. The uncertainties at the 90\% confidence level for each parameter are reported in each fitting. The Akaike Information Criterion \citep[AIC,][]{Akaike1974} and the Bayesian Information Criterion \citep[BIC,][]{Schwarz1978} are employed for model comparison. These criteria are defined as
\begin{align}
    AIC &= -2\ln{L}+2k,\\
    BIC &=-2\ln{L}+k\ln{N},
\end{align}
with the maximum likelihood $L$, the number of free parmeters $k$, and the number of spectral bins $N$. In \texttt{XSPEC}, $C\mathrm{-stat}=-2\ln{L}$ for the Cash statistic in spectral fitting. The relative preference between models is estimated using the differences of criteria,
\begin{align}
    \Delta AIC=AIC_\mathrm{APEC}-AIC_\mathrm{other},\\
    \Delta BIC=BIC_\mathrm{APEC}-BIC_\mathrm{other}.
\end{align}
The \texttt{Power-law} model or \texttt{Blackblody} model is perferred only when $\Delta AIC>2$ \citep[e.g.,][]{Burnham2002} and $\Delta BIC>6$ \citep[][]{Kass1995}.

For the catalogue-only released eROSITA data, and the upper limits, we estimated the fluxes from their count rates assuming an \texttt{APEC} model with a temperature of 10 MK, solar abundance, and zero redshift, using the \texttt{WebPIMMS}\footnote{\url{https://heasarc.gsfc.nasa.gov/cgi-bin/Tools/w3pimms/w3pimms.pl}} tool. The conversion factors from the count rates of the eROSITA sky survey in 0.2-2.3 keV and 0.2-12 keV, XMM-Newton slew survey in 0.2-12 keV, Swift-XRT observation in 0.2-12 keV, and ROSAT all-sky survey in 0.2--2 keV bands to the 0.3--10 keV flux are $8.08\times10^{-13}$, $8.27\times10^{-13}$, $1.22\times10^{-12}$ erg cm$^{-2}$ ph$^{-1}$, $2.09\times10^{-11}$ erg cm$^{-2}$ ph$^{-1}$, and $8.21\times10^{-12}$ erg cm$^{-2}$ ph$^{-1}$, respectively.

\subsubsection{Luminosities and Rossby numbers}

The X-ray-to-bolometric luminosity ratio $R_{\mathrm{X}} = L_{\mathrm{X}}/L_{\mathrm{bol}}$ is a key diagnostic of stellar magnetic activity.
The X-ray luminosity is estimated as $L_\mathrm{X}=4\pi d^2F_\mathrm{X}$, where $d$ is the distance and $F_\mathrm{X}$ is the 0.3--10 keV flux. We adopt the most stringent X-ray count-rate upper limits for each source in this work. The bolometric luminosities $L_{\mathrm{bol}}$ of RR Lyrae stars were estimated from the mode-dependent pulsation relations of \citet{Marconi2015}. The two distinct relations for fundamental- and first-overtone candidates are given as follows,

\begin{equation}\label{eq:pulsation_relation_fu}
\begin{aligned}
\log P_{\mathrm{FU}}
={}&11.347
+0.860\log\left(\frac{L_{\mathrm{bol}}}{L_{\odot}}\right)
-0.58\log\left(\frac{M}{M_{\odot}}\right)\\
&-3.43\log T_{\mathrm{eff}}
+0.024\log Z ,
\end{aligned}
\end{equation}

\begin{equation}\label{eq:pulsation_relation_fo}
\begin{aligned}
\log P_{\mathrm{FO}}
={}&11.167
+0.822\log\left(\frac{L_{\mathrm{bol}}}{L_{\odot}}\right)
-0.56\log\left(\frac{M}{M_{\odot}}\right)\\
&-3.40\log T_{\mathrm{eff}}
+0.013\log Z .
\end{aligned}
\end{equation}
For sources with unavailable parameters, we adopted $M=0.65\pm0.05\,M_\odot$ and $T_{\mathrm{eff}}=6300\pm250$\,K for fundamental-mode stars and $7200\pm300$\,K for first-overtone stars, with a metallicity prior centred on $Z=0.001$ and spanning $0.0005\lesssim Z\lesssim0.002$. For stars with unavailable Gaia metallicities, we adopted
\begin{equation}
Z=Z_\odot\,10^{[\mathrm{M/H}]},
\qquad
10^{-4}\leq Z\leq0.02,
\end{equation}
using the solar metallicity $Z_\odot=0.0142$ \citep{Asplund2009}.
The luminosities are the medians of $10^5$ Monte Carlo realisations, with
uncertainties given by the 16th and 84th percentiles. 
The confidence interval of $R_\mathrm{X}$ is estimated as $[L_\mathrm{X, min}/L_\mathrm{bol, max}, L_\mathrm{X, max}/L_\mathrm{bol, min}]$, where the distance uncertainty is neglected because the X-ray flux uncertainty is much larger.

To determine another key parameter, the Rossby number $\mathrm{Ro}$, we need to evaluate the rotation period $P_{\rm rot}$ and the convective turnover time $\tau$. Because direct rotation periods are unavailable for most stars, we adopt $R_\star=5R_\odot$ and $U_{\rm rot}=10\,\mathrm{km\,s^{-1}}$ with an adopted velocity range of $4$--$16\,\mathrm{km\,s^{-1}}$ \citep{Preston2019}, giving $P_{\rm rot}=25.45^{+38.18}_{-9.54}\,\mathrm{d}$. Following
\citet{Noyes1984},
\begin{equation}
\log\tau=
\begin{cases}
\begin{aligned}
1.362-0.166x_{B-V}+0.025x_{B-V}^{2}\\
\quad-5.323x_{B-V}^{3},
\end{aligned}
& x_{B-V}>0,\\[1mm]
1.362-0.14x_{B-V}, & x_{B-V}<0,
\end{cases}
\end{equation}
where $x_{B-V}=1-(B-V)_{\rm adopt}$. The adopted colour is defined as $(B-V)_{\rm adopt}=(B-V)-E(B-V)$ when a reddening estimate is available; otherwise, the observed $B-V$ colour is used. Since no uncertainties are provided for the adopted $E(B-V)$ values, they are treated as fixed. The uncertainty in $B-V$ is propagated as $\sigma_{B-V}=\sqrt{\sigma_B^2+\sigma_V^2}$.

\section{Numerical behaviour of RR Lyrae star atmosphere}
\label{sec:simulation}

\begin{figure}[!t]
    \centering
    \includegraphics[width=\linewidth]
    {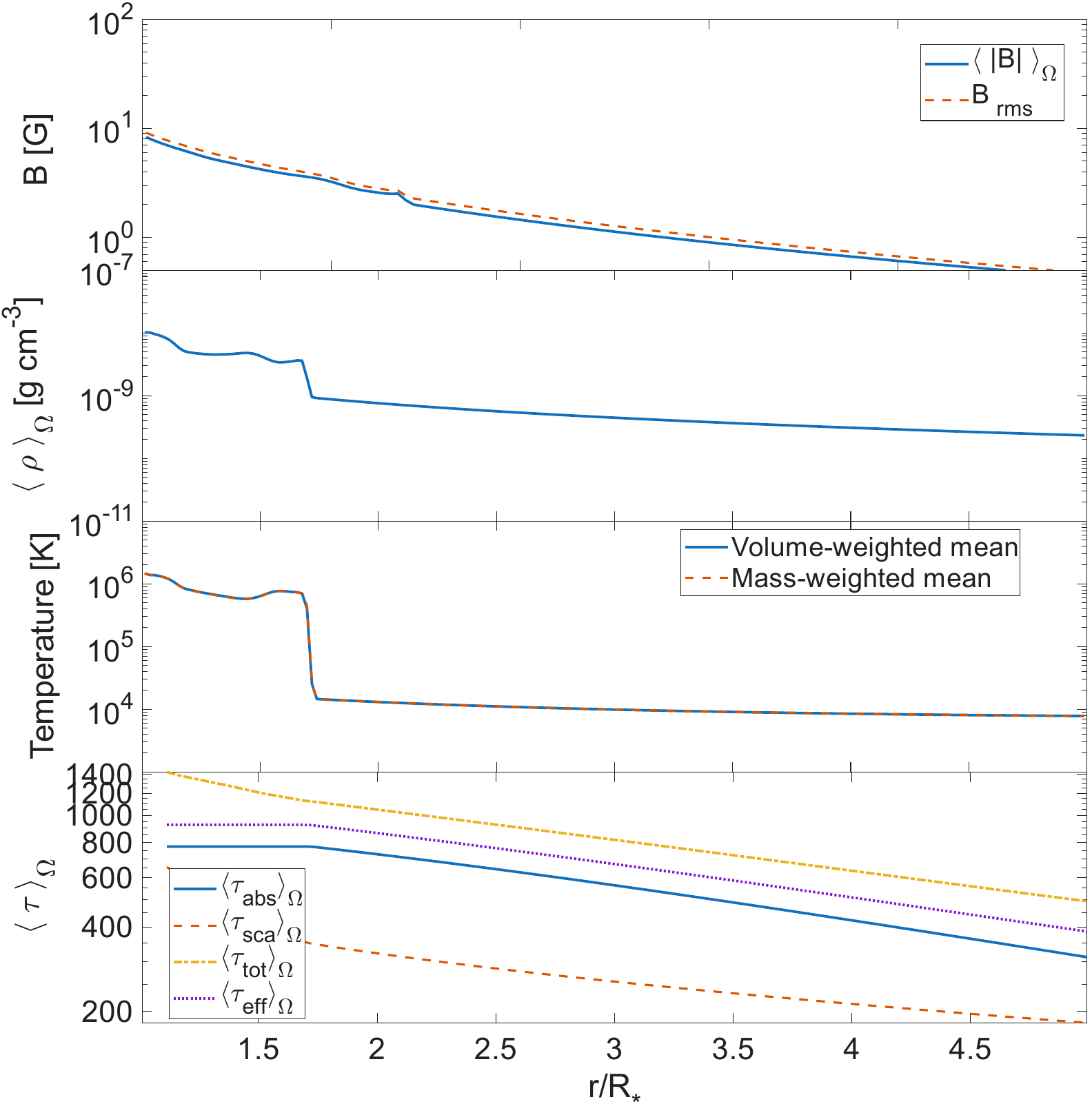}
    \caption{Angle-averaged radial profiles of the magnetic-field strength,
    temperature, density, and optical depth at the cycle phase $\phi=$ 0.6. }
    \label{fig_r_p_i_p}
\end{figure}

\begin{figure*}[!t]
    \centering

    \captionsetup[subfigure]{labelformat=empty}

    \begin{subfigure}[t]{0.22\textwidth}
        \centering
        \includegraphics[
            width=\linewidth,
            trim=150 115 200 120,
            clip
        ]{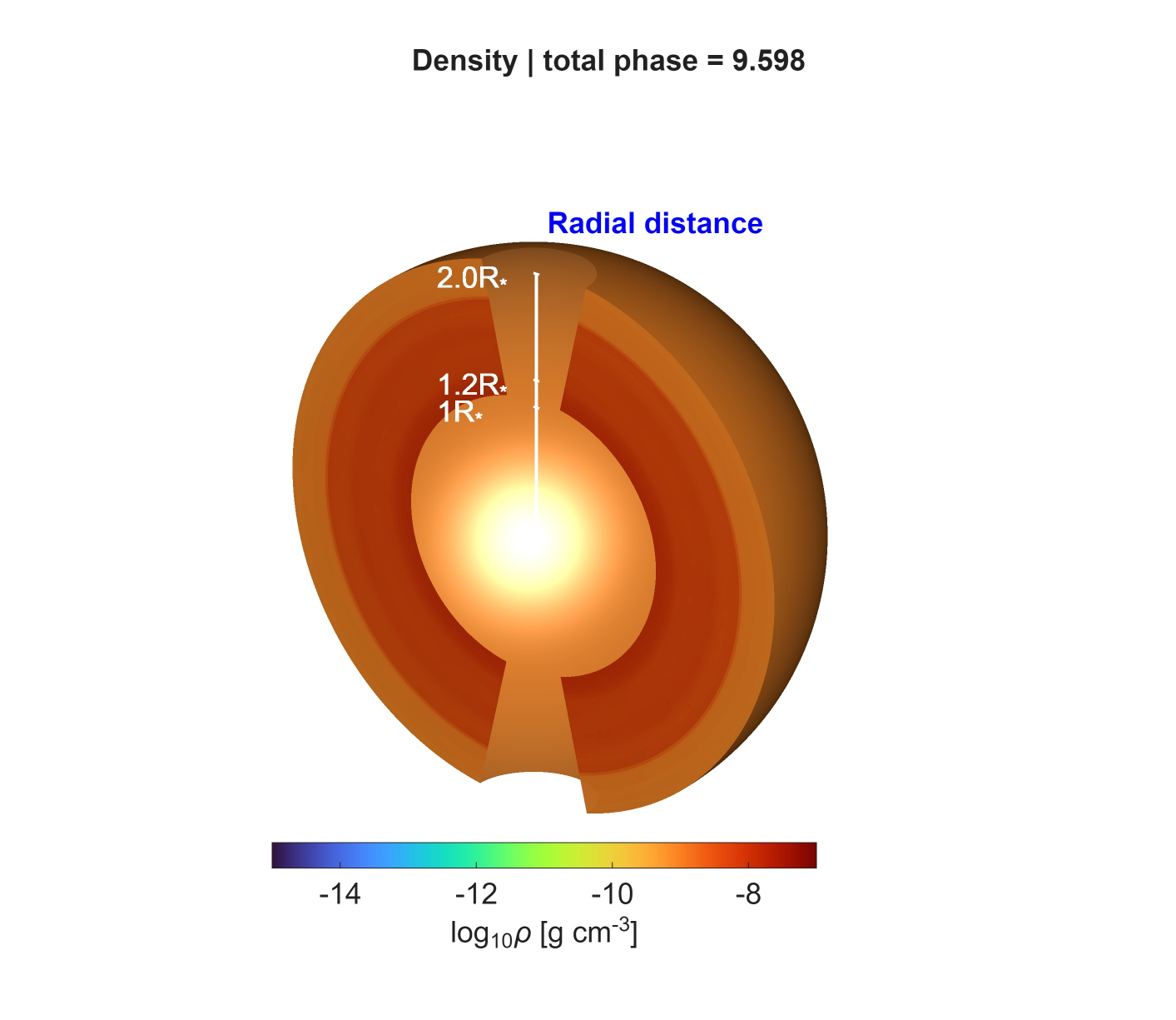}
        \caption{}
        \label{fig_h_rho_1}
    \end{subfigure}
    \hfill
    \begin{subfigure}[t]{0.22\textwidth}
        \centering
        \includegraphics[
            width=\linewidth,
            trim=150 115 200 120,
            clip
        ]{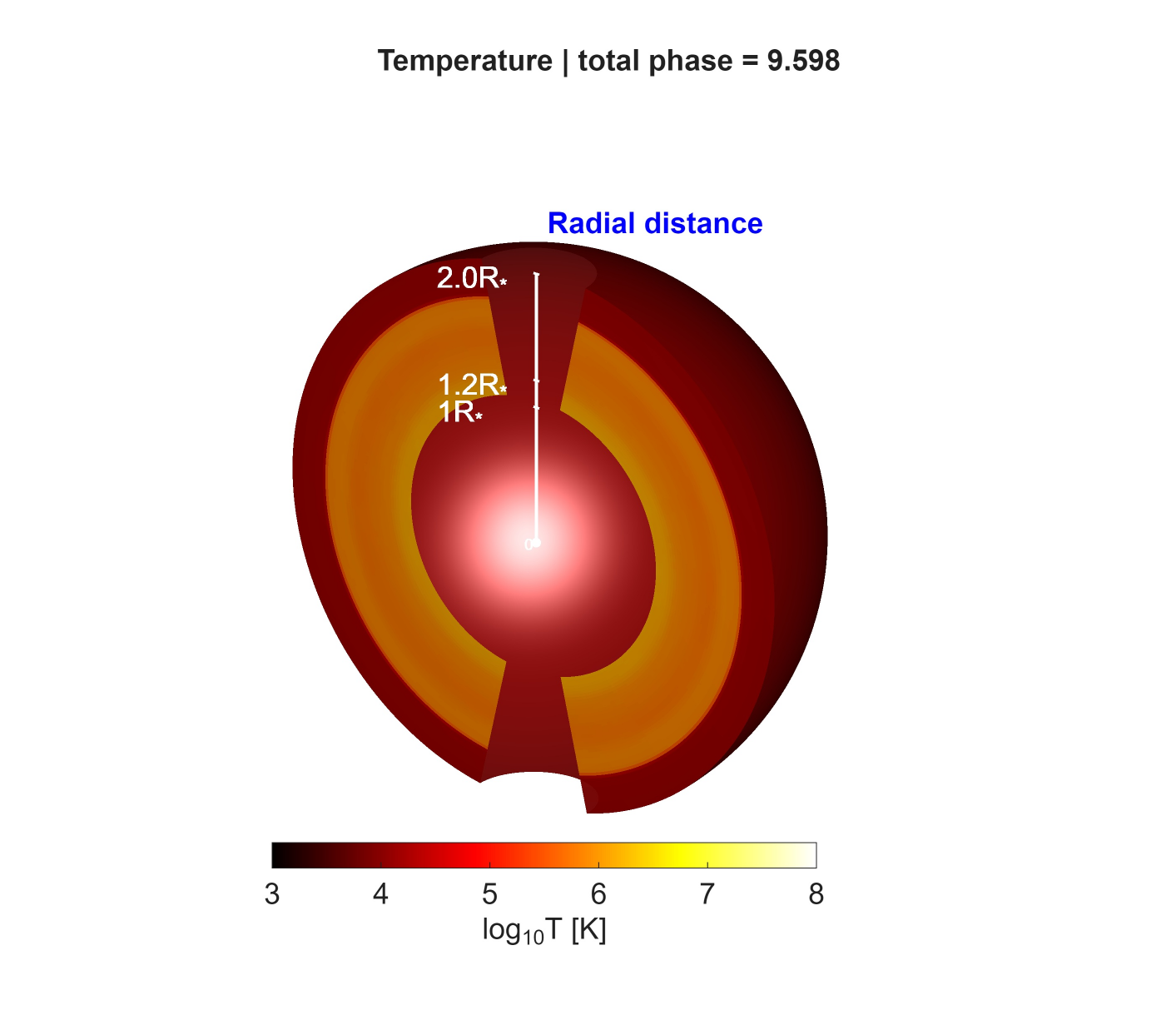}
        \caption{}
        \label{fig_h_tem_1}
    \end{subfigure}
    \hfill
    \begin{subfigure}[t]{0.22\textwidth}
        \centering
        \includegraphics[
            width=\linewidth,
            trim=150 115 200 120,
            clip
        ]{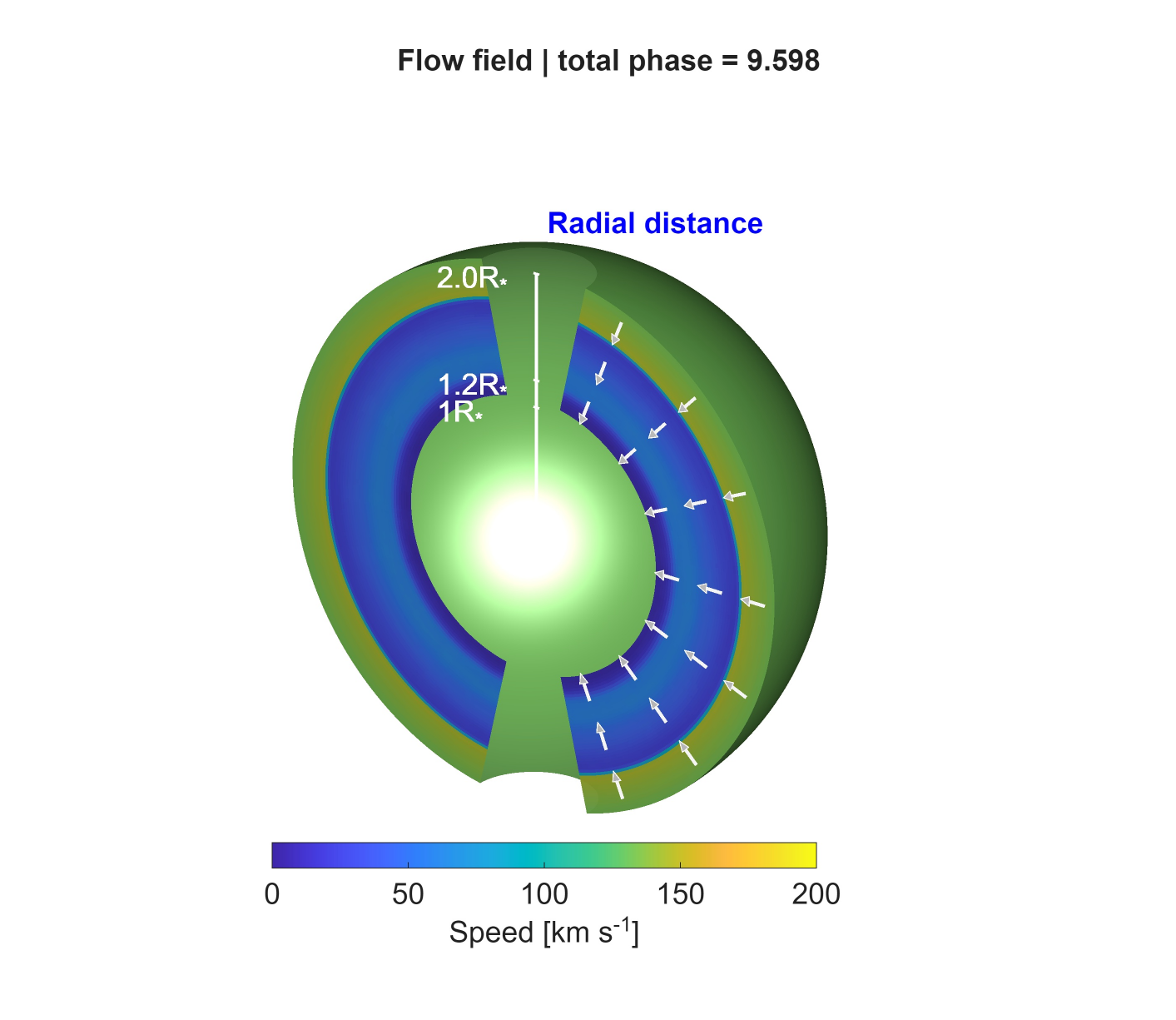}
        \caption{}
        \label{fig_h_v_1}
    \end{subfigure}
    \hfill
    \begin{subfigure}[t]{0.22\textwidth}
        \centering
        \includegraphics[
            width=\linewidth,
            trim=150 115 200 120,
            clip
        ]{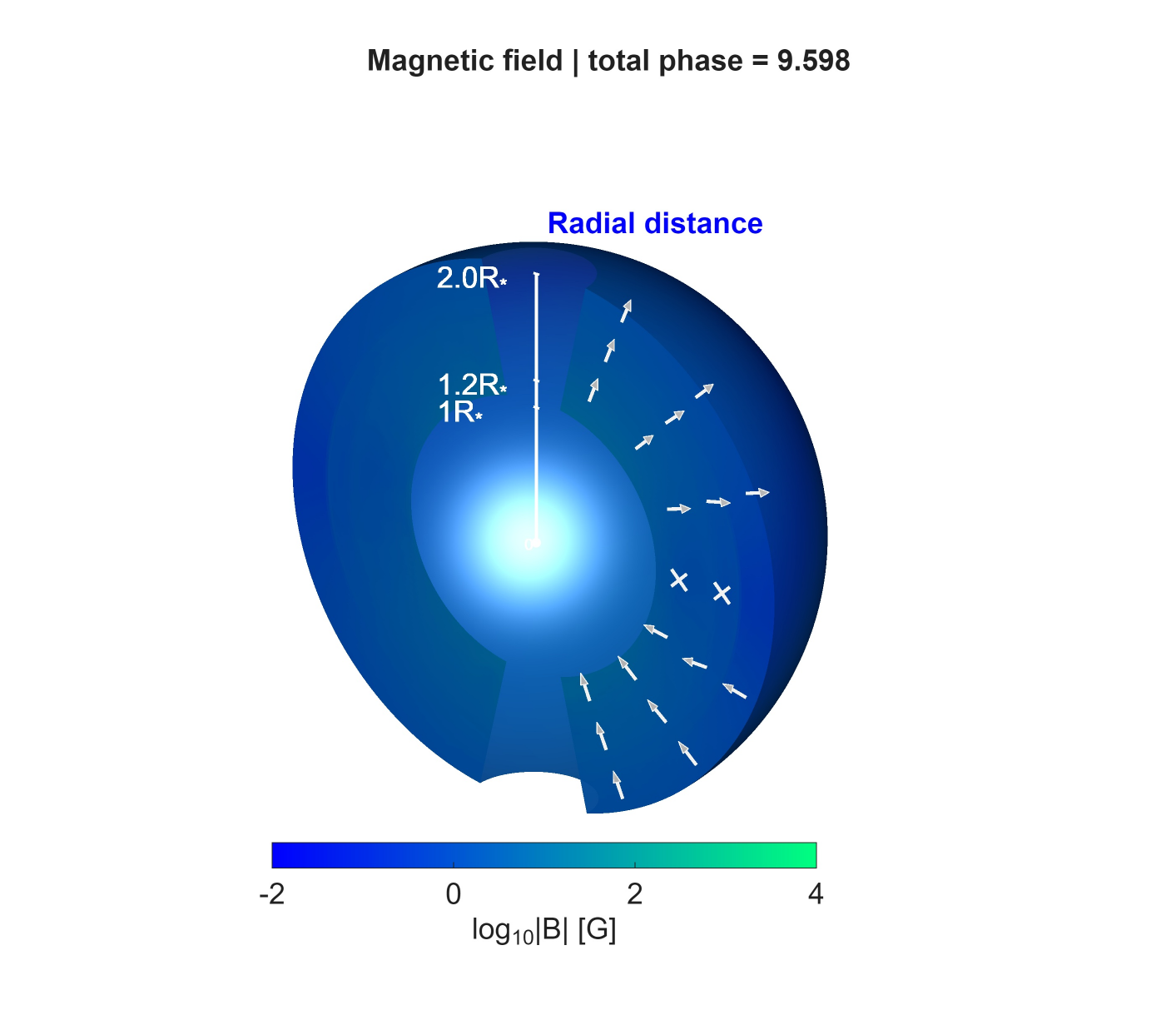}
        \caption{}
        \label{fig_h_mag_1}
    \end{subfigure}

    \begin{subfigure}[t]{0.22\textwidth}
        \centering
        \includegraphics[
            width=1.1\linewidth,
            trim=190 115 220 120,
            clip
        ]{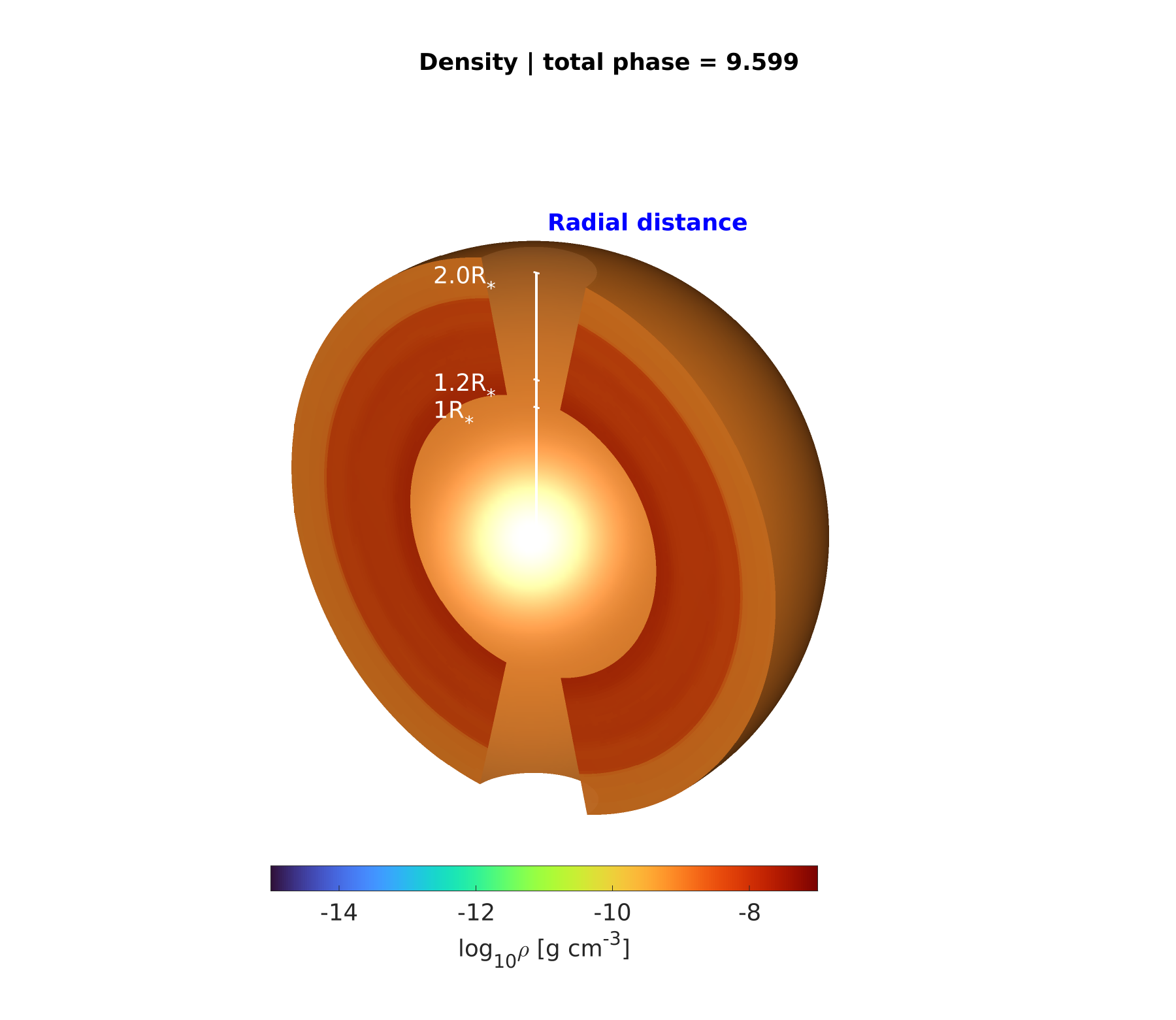}
        \caption{}
        \label{fig_h_rho_2}
    \end{subfigure}
    \hfill
    \begin{subfigure}[t]{0.22\textwidth}
        \centering
        \includegraphics[
            width=1.1\linewidth,
            trim=190 115 220 120,
            clip
        ]{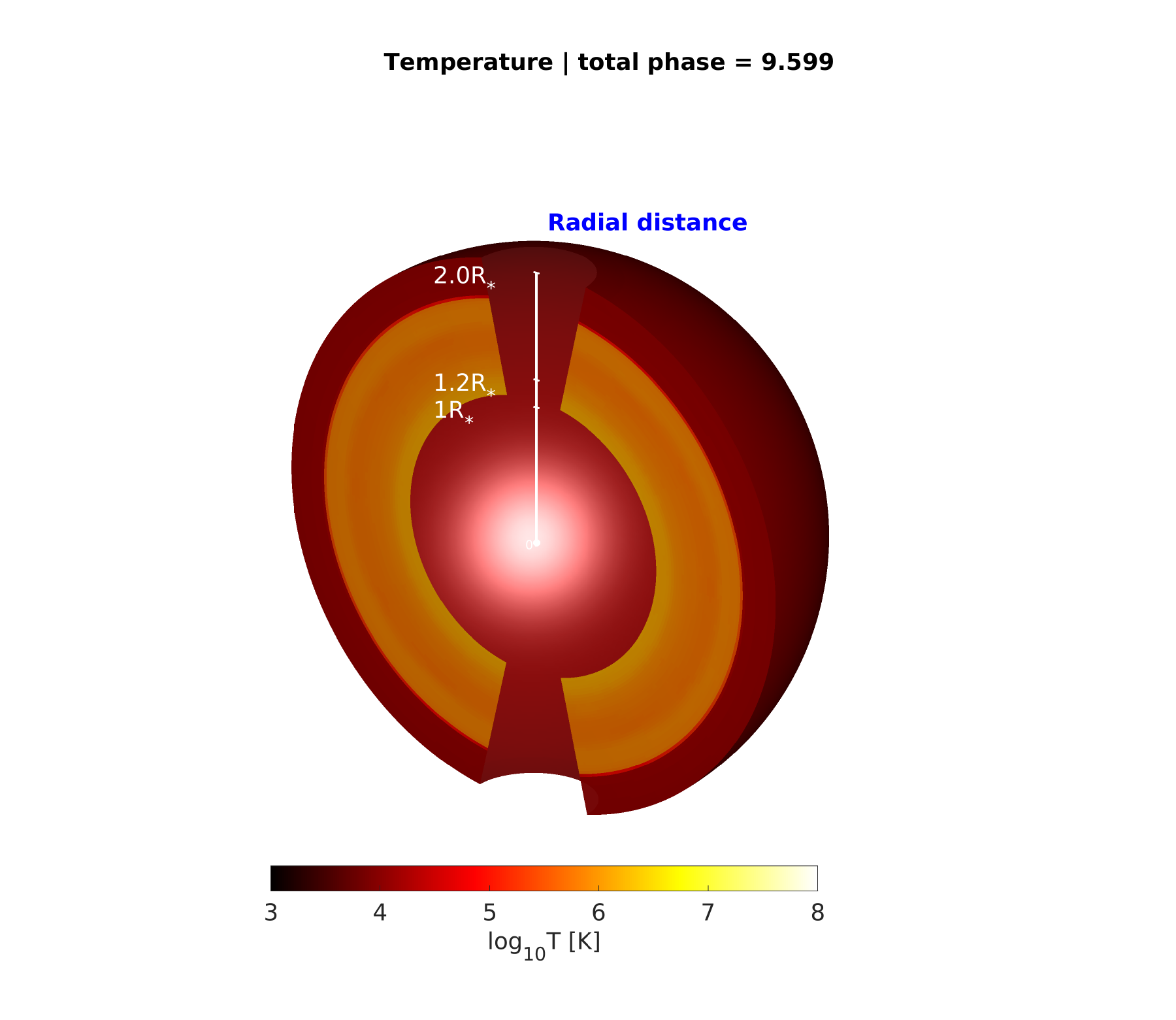}
        \caption{}
        \label{fig_h_tem_2}
    \end{subfigure}
    \hfill
    \begin{subfigure}[t]{0.22\textwidth}
        \centering
        \includegraphics[
            width=1.1\linewidth,
            trim=190 115 220 120,
            clip
        ]{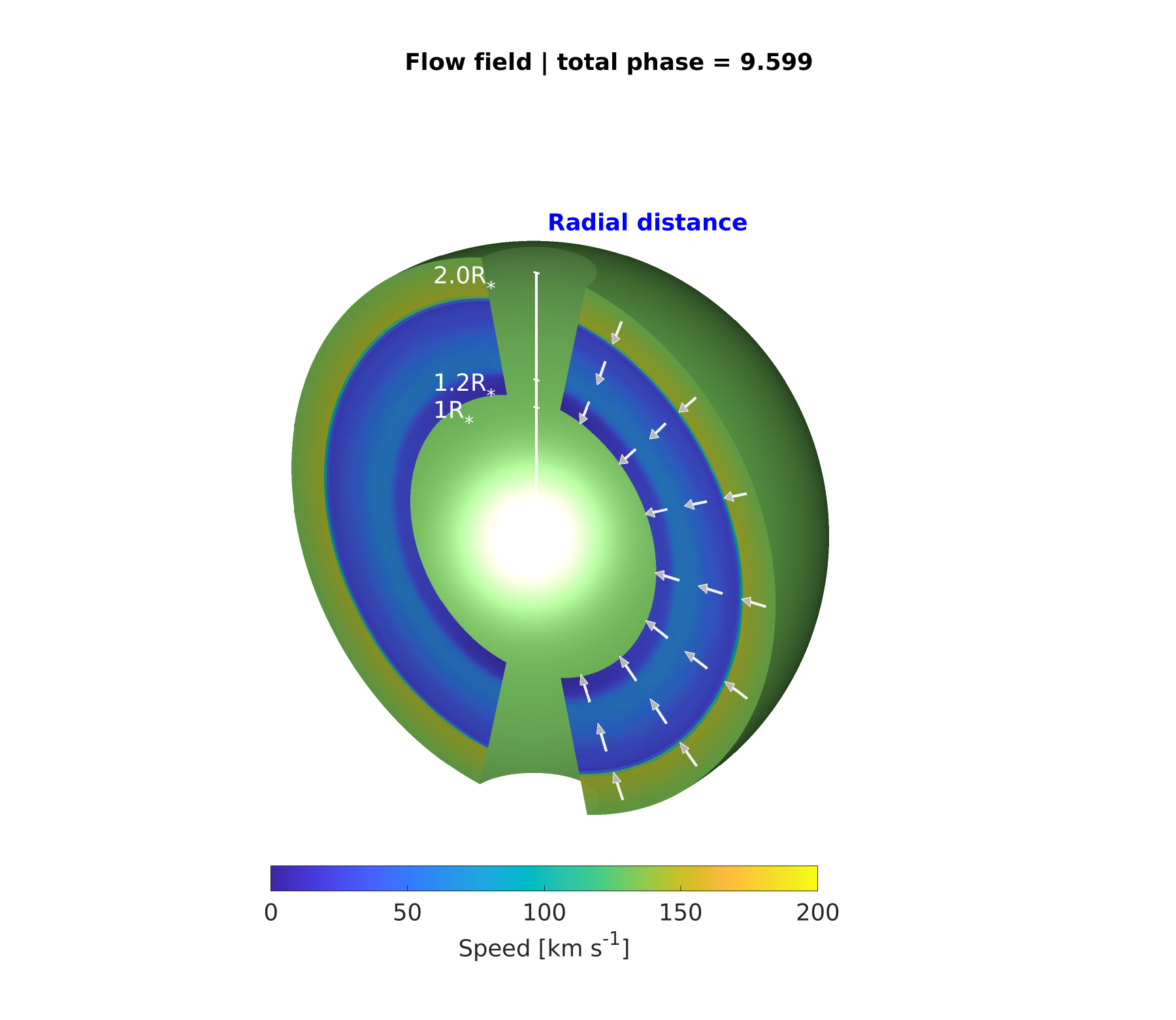}
        \caption{}
        \label{fig_h_v_2}
    \end{subfigure}
    \hfill
    \begin{subfigure}[t]{0.22\textwidth}
        \centering
        \includegraphics[
            width=1.1\linewidth,
            trim=190 115 220 120,
            clip
        ]{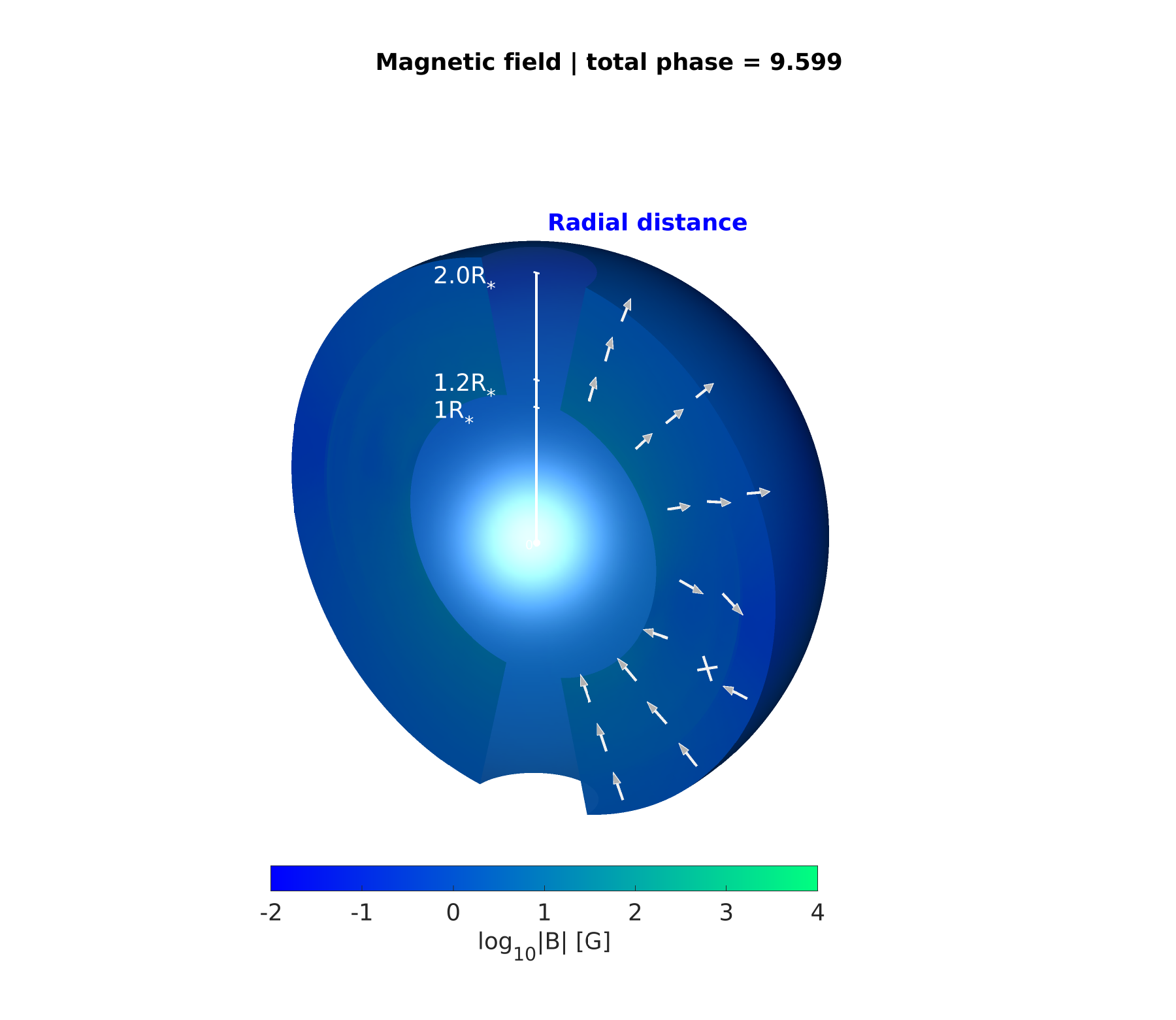}
        \caption{}
        \label{fig_h_mag_2}
    \end{subfigure}

    \begin{subfigure}[t]{0.22\textwidth}
        \centering
        \includegraphics[
            width=\linewidth,
            trim=150 115 200 120,
            clip
        ]{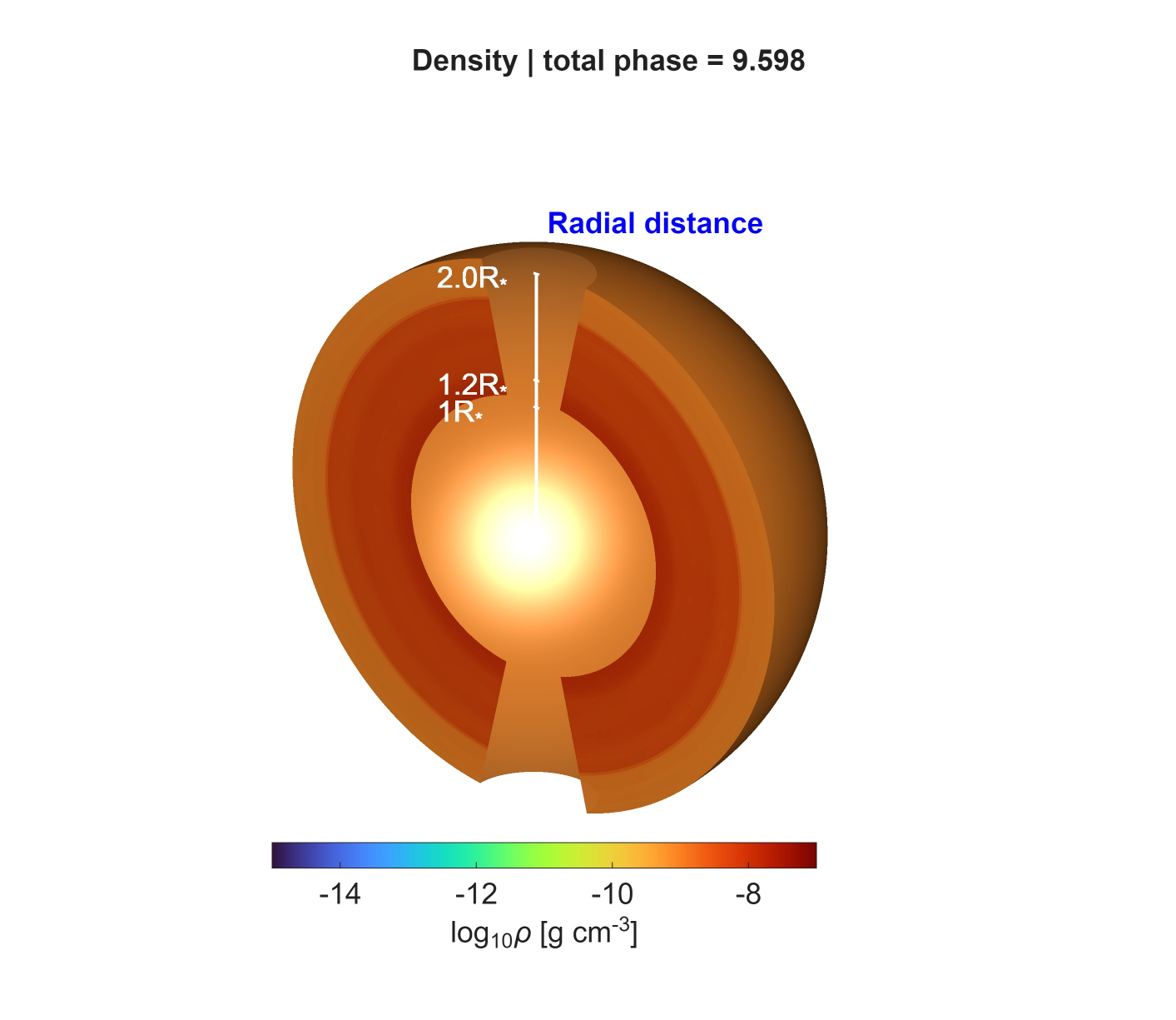}
        \caption{}
        \label{fig_h_rho_3}
    \end{subfigure}
    \hfill
    \begin{subfigure}[t]{0.22\textwidth}
        \centering
        \includegraphics[
            width=\linewidth,
            trim=150 115 200 120,
            clip
        ]{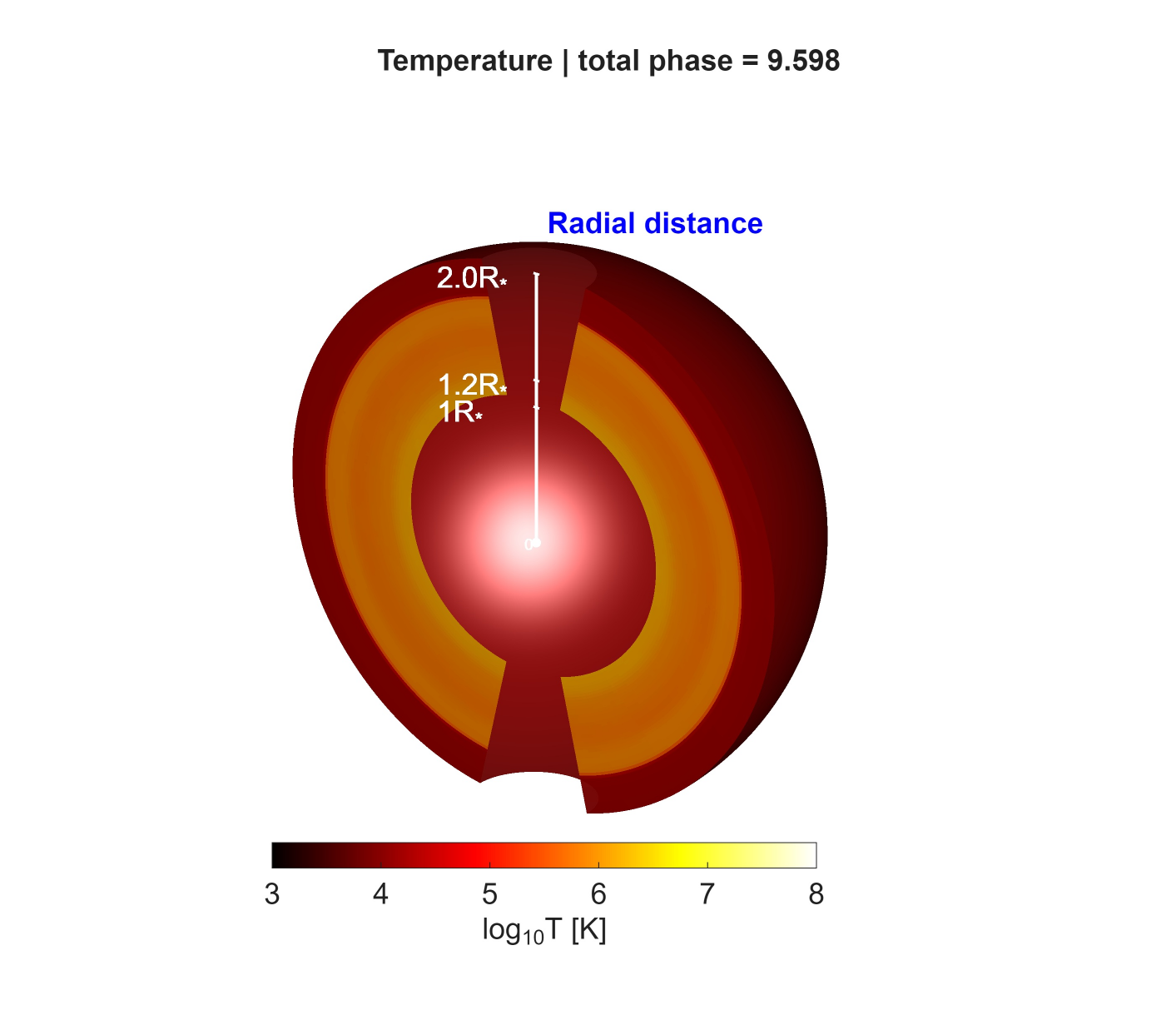}
        \caption{}
        \label{fig_h_tem_3}
    \end{subfigure}
    \hfill
    \begin{subfigure}[t]{0.22\textwidth}
        \centering
        \includegraphics[
            width=\linewidth,
            trim=150 115 200 120,
            clip
        ]{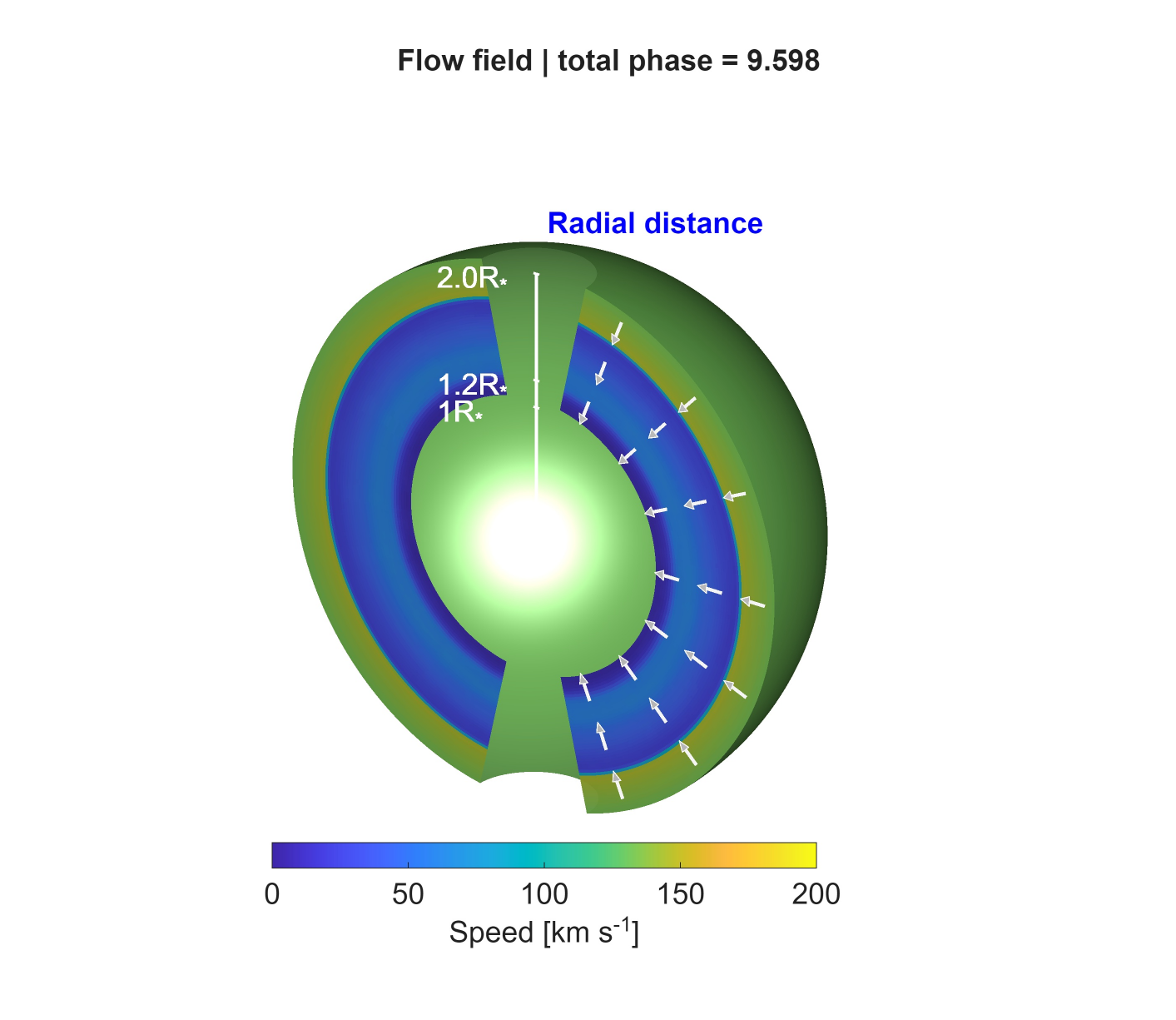}
        \caption{}
        \label{fig_h_v_3}
    \end{subfigure}
    \hfill
    \begin{subfigure}[t]{0.22\textwidth}
        \centering
        \includegraphics[
            width=\linewidth,
            trim=150 115 200 120,
            clip
        ]{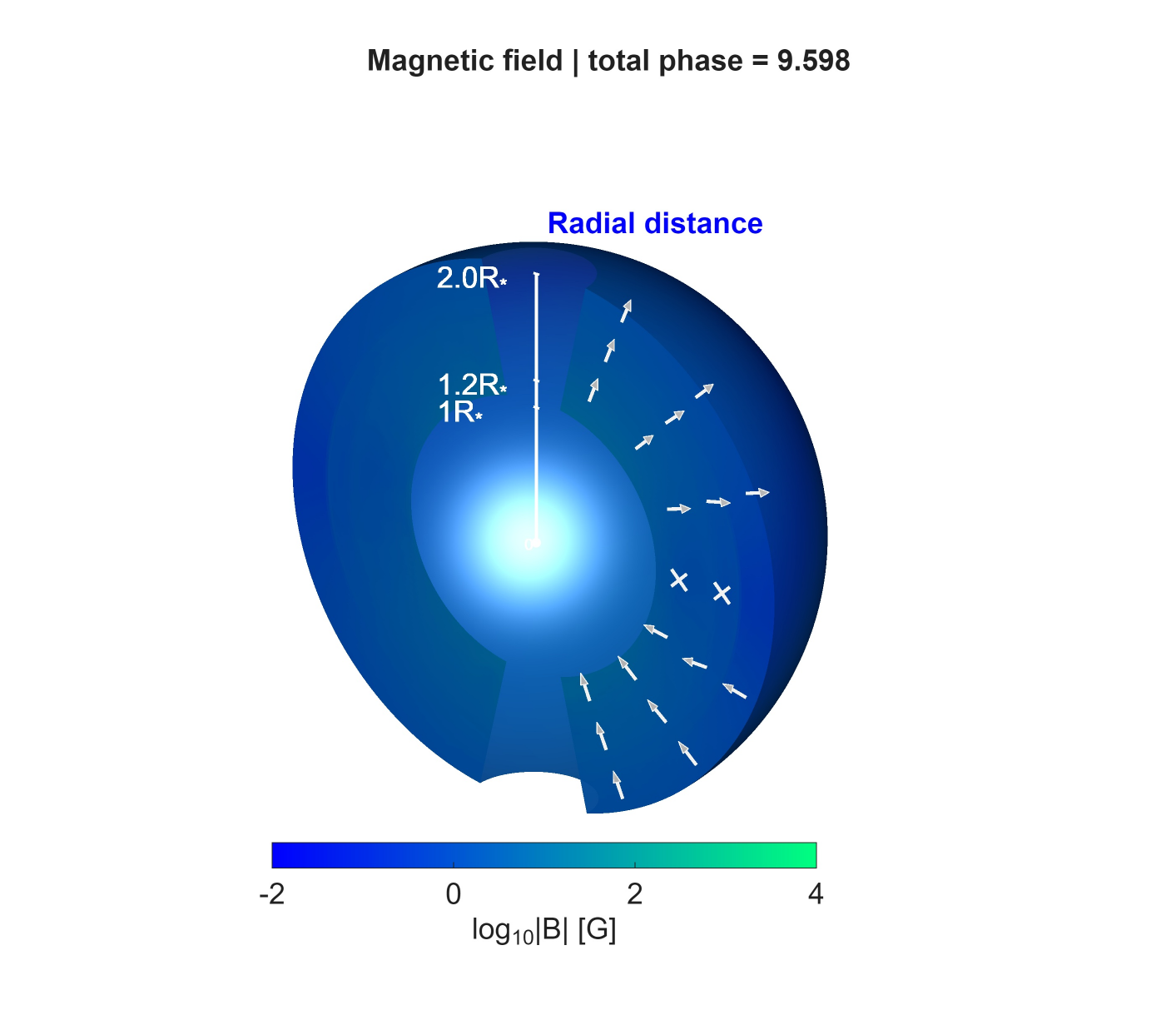}
        \caption{}
        \label{fig_h_mag_3}
    \end{subfigure}

    \begin{subfigure}[t]{0.22\textwidth}
        \centering
        \includegraphics[
            width=\linewidth,
            trim=150 40 200 120,
            clip
        ]{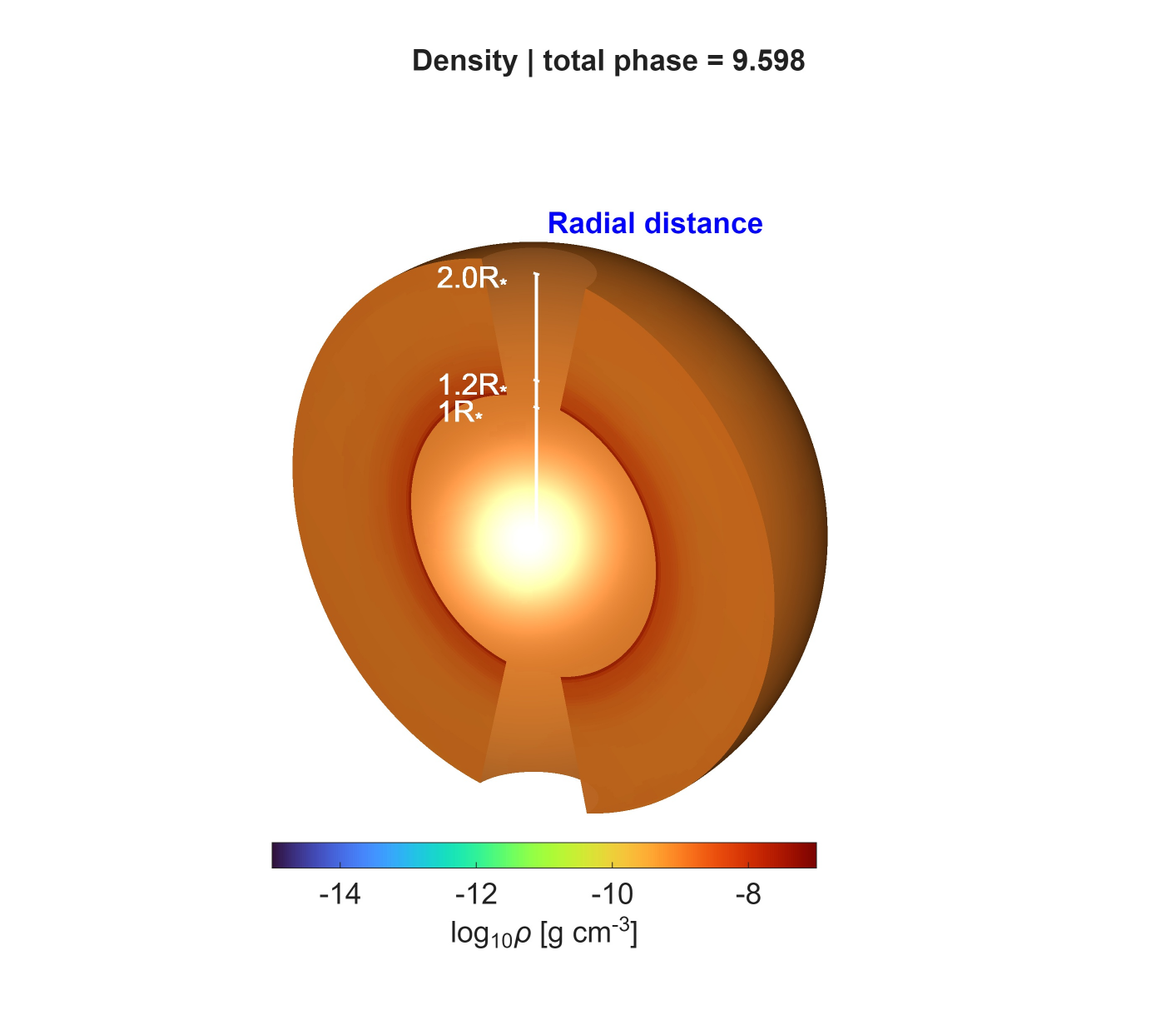}
        \caption{}
        \label{fig_h_rho_4}
    \end{subfigure}
    \hfill
    \begin{subfigure}[t]{0.22\textwidth}
        \centering
        \includegraphics[
            width=\linewidth,
            trim=150 40 200 120,
            clip
        ]{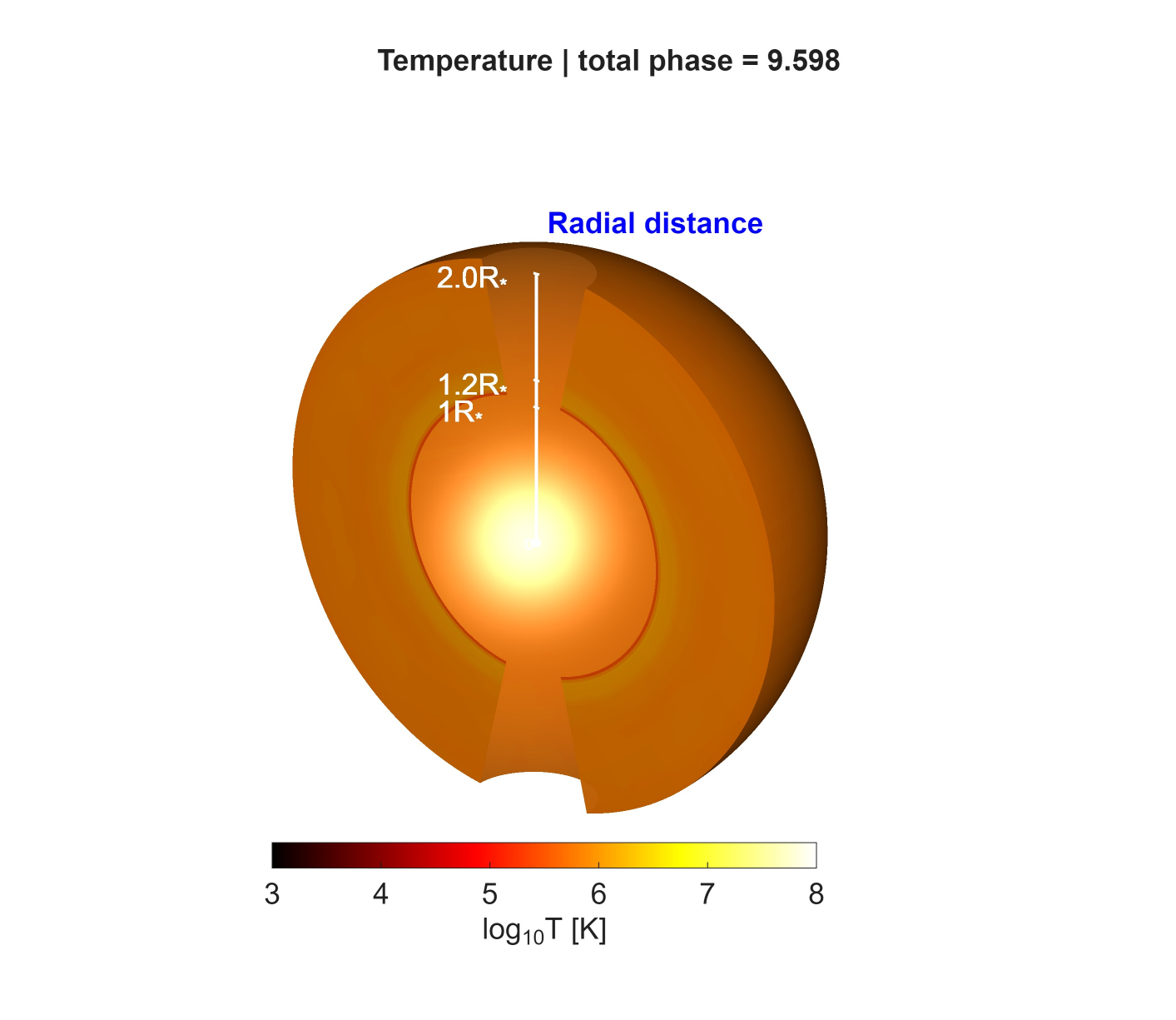}
        \caption{}
        \label{fig_h_tem_4}
    \end{subfigure}
    \hfill
    \begin{subfigure}[t]{0.22\textwidth}
        \centering
        \includegraphics[
            width=\linewidth,
            trim=150 40 194 120,
            clip
        ]{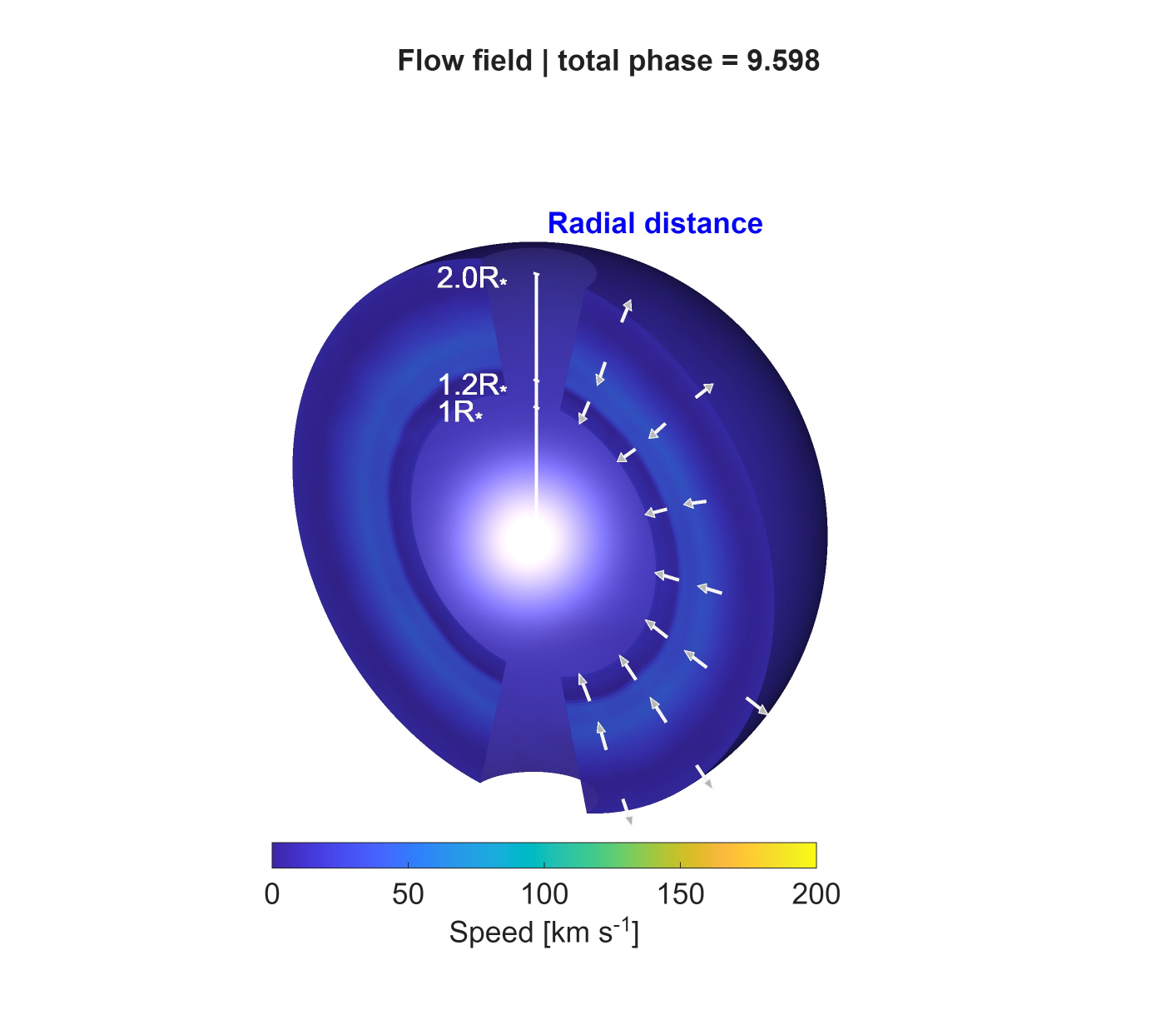}
        \caption{}
        \label{fig_h_v_4}
    \end{subfigure}
    \hfill
    \begin{subfigure}[t]{0.22\textwidth}
        \centering
        \includegraphics[
            width=\linewidth,
            trim=150 40 200 120,
            clip
        ]{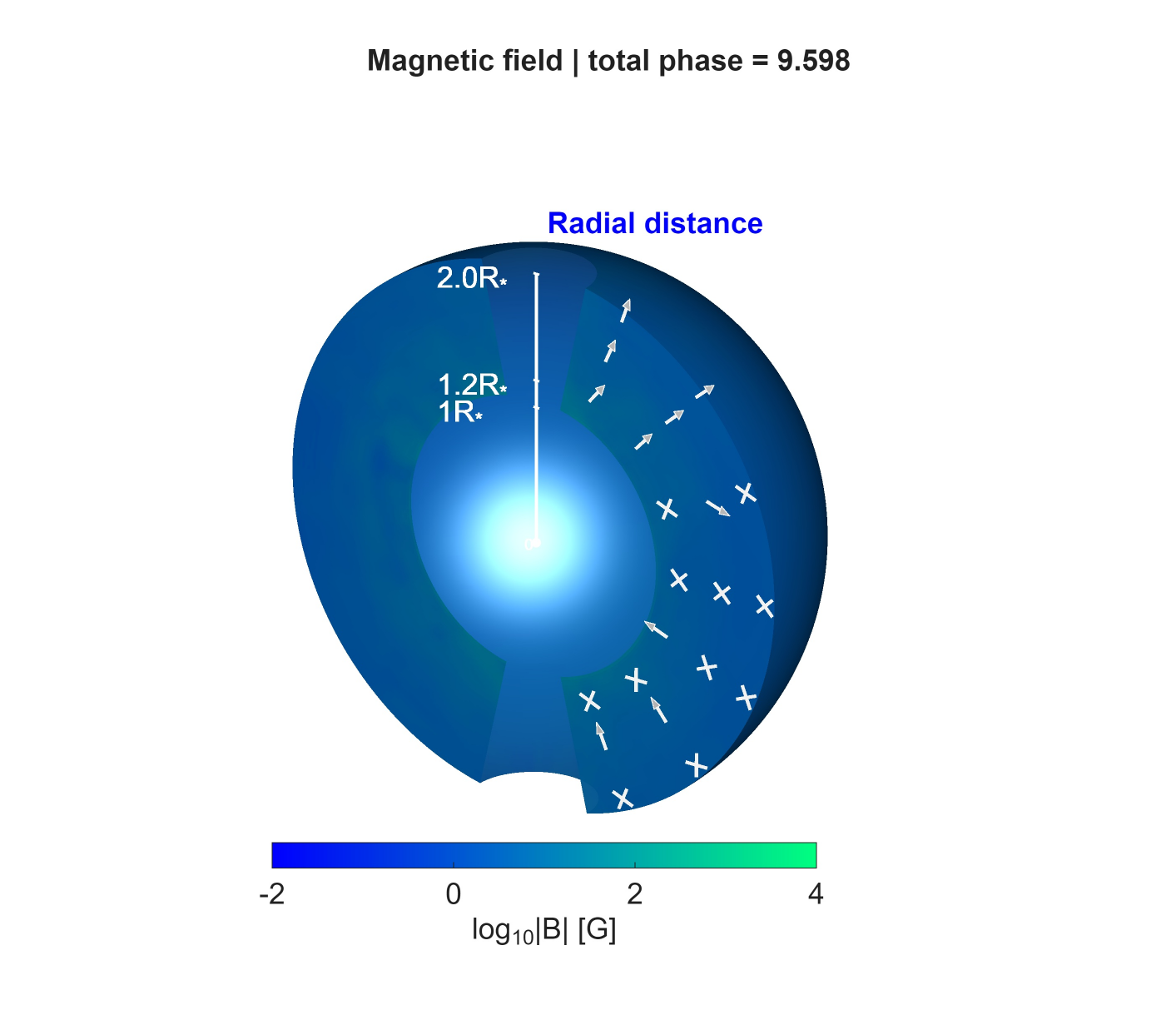}
        \caption{}
        \label{fig_h_mag_4}
    \end{subfigure}
    \vspace{-2mm}
    \caption{Atmospheric structure at $\phi=$ 0.60. Columns show density, temperature, flow speed, and magnetic-field strength. Rows, from top to bottom, correspond to: $V_{\rm rot}=5\,\mathrm{km\,s^{-1}}$  with current-dependent anomalous resistivity (Eq.~\ref{eq_J_1}) and $\rho\propto r^{-2}$; $V_{\rm rot}=50\,\mathrm{km\,s^{-1}}$  with current-dependent anomalous resistivity and $\rho\propto r^{-2}$; $V_{\rm rot}=5\,\mathrm{km\,s^{-1}}$ without current-dependent anomalous resistivity and $\rho\propto r^{-2}$; and $V_{\rm rot}=5\,\mathrm{km\,s^{-1}}$ with current-dependent anomalous resistivity and $\rho\propto r^{-3}$. An accompanying movie illustrates the temporal evolution of these four quantities for the model shown in the first row. The associated movie is available online. }
    \label{fig:simulation_behavior}
\end{figure*}

Figure~\ref{fig_r_p_i_p} shows the angle-averaged radial profiles of the
magnetic-field strength, temperature, density, and optical depth. At least one sharp
transitions are visible in the density and temperature profiles, indicating
the presence of multiple outward-propagating shock fronts. Because the
profiles are averaged over the angular directions, localised temperature
peaks are smoothed out, and the maximum temperature in the mean profile is
therefore substantially lower than the local maximum found in the
three-dimensional distribution (Figure~\ref{fig:simulation_behavior}).

Figure~\ref{fig:simulation_behavior} shows the spatial distributions of
density, temperature, flow speed, and magnetic-field strength at the cycle
phase $\phi=$ 0.60, after the initial transient. All four quantities exhibit pronounced spatial variations associated with
the radial propagation of the shock fronts. 
The maximum Mach number over the full pulsation cycle reaches $\sim10$ for the first three rows and $\sim8$ for the fourth row within the region $R_\star\leq r\leq2R_\star$.
The structures are not perfectly
spherically symmetric, indicating that the shock response varies moderately
with polar and azimuthal angles.

The first and the third rows of Figure~\ref{fig:simulation_behavior} show no significant
difference between the models with and without the magnetic-reconnection
prescription. Their density, velocity, and temperature structures remain
broadly similar, although small local differences are present. In both
models, localised regions reach temperatures above
$10^{6}\,\mathrm{K}$ with a typical value of $\sim 6\times 10^{6}$. Because these hot regions ($\sim 1\times10^{7}$ K) also occur when the reconnection prescription is disabled, their formation is more naturally
associated with compression and heating by the boundary-driven shocks than
with reconnection-related energy release. These hot regions are embedded
within a dense atmosphere with a large modelled optical depth
($\tau_{\mathrm{opt}}\sim10^{3}$) as shown in Figure~\ref{fig_r_p_i_p}, implying that X-rays generated there may be strongly
attenuated or reprocessed before escaping. Even if these hot region were occasionally exposed in the later evolution, it would be expected to exhibit a strong absorption feature in the soft X-ray band.

Moreover, the magnetic-field strength remains well below the characteristic field amplitude of $400\,\mathrm{G}$ throughout the displayed region, with a typical value of $\sim3\,\mathrm{G}$ and a maximum of $\sim30\,\mathrm{G}$. Within the limitations of the present model, this indicates that the propagating shocks do not produce substantial magnetic-field amplification. The plasma beta $\beta$ has a typical value of $\sim3\times10^{5}$ and reaches a maximum of $\sim2\times10^{7}$, showing that the plasma is strongly gas-pressure dominated. Together with the fact that the high-temperature regions are located immediately downstream of the shock fronts (see Figure~\ref{fig_r_p_i_p}), these results indicate that shock heating dominates the thermal energetics, whereas magnetic-energy release, including any potential contribution from magnetic reconnection, is energetically subdominant. The interaction between the shock waves and the magnetic field therefore remains weak during these processes.

The more rapidly rotating model, shown in the second row, 
exhibits no substantial differences in the magnitudes of these physical
quantities compared with the reference model. The main differences occur in
the local orientation and topology of the magnetic field. This suggests that
the higher tangential rotational velocity primarily modifies the magnetic-field
configuration in localised regions, without substantially altering the overall
thermodynamic and dynamical properties of the atmosphere.

The fourth row, corresponding to the model initialised with
$\rho\propto r^{-3}$, shows that the radial density distribution is
strongly influenced by the adopted initial density profile. In this case,
the density decreases more rapidly with radius than in the reference
$\rho\propto r^{-2}$ model. The lower density in the outer atmosphere may
also contribute to the persistence of relatively high temperatures and low
flow speeds in the same region. In addition, the velocity field exhibits
different local directions, while the magnetic field generally reaches
higher strengths and shows noticeable changes in both its spatial
distribution and orientation.

In addition, the reference $\rho\propto r^{-2}$ profile provides a simple approximation
to the extended outer atmosphere, but does not reproduce the more rapid
density decrease expected close to the photosphere, which was avoided here
for numerical stability. A more realistic atmospheric stratification,
particularly across the photospheric and inner-atmospheric layers, should
therefore be incorporated in future simulations.

\section{X-ray properties of RR Lyrae stars}
\label{sec:observations}

Through MHD simulations, we found that magnetic reconnection is energetically negligible for the shocks. To further investigate the interaction between shocks and magnetic reconnection in RR Lyrae stars, we systematically searched for their X-ray counterparts, as described in Section~\ref{sec:obs_data}. After data cleansing, we found 18 X-ray counterparts associated with 11 isolated RR Lyrae stars, as shown in Table~\ref{tab:rr_x_cat}. So, do these X-ray emissions originate from shock-heated electrons?

\begin{table*}[t]
{\scriptsize
\renewcommand{\arraystretch}{1.15}
\setlength{\tabcolsep}{2.5pt}
\caption{The sample of RR Lyrae stars with X-ray detections.}
\label{tab:rr_x_cat}
\begin{tabular*}{\textwidth}{l l l l c c c c c c c}
\hline\hline
RR Lyrae candidate & RA & Dec & {X-ray counterpart} & Distance & {$F_{\rm X, APEC}$} & {$L_{\rm X, APEC}$} & $L_{\rm bol}^{(a)}$ & $T_\mathrm{eff}$ & HJD$_{0}^{(b)}$ & Period$^{(b)}$ \\
& deg & deg & & pc & erg cm$^{-2}$ s$^{-1}$ & erg s$^{-1}$ & $L_\odot$ & K & day & day \\
(1) & (2) & (3) & (4) & (5) & (6) & (7) & (8) & (9) & (10) & (11) \\
\hline
V* CK Eri & 30.0238 & -55.5769 & 1eRASS J020006.4-553439 & 650.9993 & $2.7^{+1.8}_{-2.2}\times 10^{-13}$ & $1.4^{+0.9}_{-1.2}\times 10^{31}$ & $165.6^{+74.0}_{-51.6}$ & \ldots & \ldots & 0.87690$^{(c)}$ \\
V* CK Eri & 30.0238 & -55.5769 & 3eRASS J020005.7-553437 & 650.9993 & $2.7^{+0.3}_{-0.2}\times 10^{-13}$ & $1.4^{+0.1}_{-0.1}\times 10^{31}$ & $165.6^{+74.0}_{-51.6}$ & \ldots & \ldots & 0.87690$^{(c)}$ \\
2MASS J05533378-1022474 & 88.3908 & -10.3798 & 4XMM J055333.8-102247 & 770.001 & $0.8^{+1.4}_{-0.3}\times 10^{-14}$ & $5.6^{+9.9}_{-2.1}\times 10^{29}$ & $58.13^{+12.88}_{-10.55}$ & $6366.6^{+53.8}_{-40.0}$ & 53709.4706 & 0.70338$^{(d)}$\\
2MASS J05533378-1022474 & 88.3908 & -10.3798 & 3eRASS J055333.9-102248 & 770.001 & $1.3^{+0.6}_{-0.6}\times 10^{-14}$ & $9.2^{+4.3}_{-4.3}\times 10^{29}$ & $58.13^{+12.88}_{-10.55}$ & $6366.6^{+53.8}_{-40.0}$ & 53709.4706 & 0.70338$^{(d)}$ \\
{[DCT2018] F20a 21004} & 112.2230 & -32.2830 & 1eRASS J072853.3-321656 & 212.265 & $3.4^{+1.6}_{-1.6}\times 10^{-14}$ & $1.8^{+0.9}_{-0.8}\times 10^{29}$ & $71.18^{+22.37}_{-17.16}$ & \ldots & 55875.986 & 0.885 \\
{[DCT2018] F20a 21004} & 112.2230 & -32.2830 & 3eRASS J072853.5-321657 & 212.265 & $5.5^{+1.2}_{-1.2}\times 10^{-14}$ & $3.0^{+0.6}_{-0.7}\times 10^{29}$ & $71.18^{+22.37}_{-17.16}$ & \ldots & 55875.986 & 0.885 \\
Gaia DR3 5422847805545055872 & 140.5456 & -45.7665 & 1eRASS J092211.3-454557 & 770.951 & $3.0^{+1.6}_{-1.6}\times 10^{-14}$ & $2.1^{+1.2}_{-1.1}\times 10^{30}$ & $37.01^{+8.09}_{-6.69}$ & $5787.3^{+18.5}_{-16.1}$ & 56862.13520$^{(e)}$ & 0.63579 \\
Gaia DR3 5422847805545055872 & 140.5456 & -45.7665 & 3eRASS J092210.9-454601 & 770.951 & $3.1^{+0.9}_{-1.0}\times 10^{-14}$ & $2.2^{+0.7}_{-0.7}\times 10^{30}$ & $37.01^{+8.09}_{-6.69}$ & $5787.3^{+18.5}_{-16.1}$ & 56862.13520$^{(e)}$ & 0.63579 \\
V* BY UMa & 179.5922 & 55.1615 & 4XMM J115822.1+550940 & 8050 & $3.5^{+8.0}_{-2.5}\times 10^{-14}$ & $2.7^{+6.2}_{-1.9}\times 10^{32}$ & $57.55^{+12.88}_{-10.63}$ & $6573.8^{+48.7}_{-80.1}$ & 55989.7212 & 0.60621 \\
V* V371 Cen & 184.6053 & -43.0520 & 1eRASS J121825.1-430305 & 445.276 & $2.7^{+1.2}_{-1.2}\times 10^{-14}$ & $6.5^{+2.8}_{-2.9}\times 10^{29}$ & $46.49^{+17.71}_{-12.90}$ & $6401.4^{+11.9}_{-10.4}$ & 51872.408 & 0.446114 \\
V* V371 Cen & 184.6053 & -43.0520 & 3eRASS J121825.0-430308 & 445.276 & $2.8^{+0.8}_{-0.7}\times 10^{-14}$ & $6.7^{+1.7}_{-1.7}\times 10^{29}$ & $46.49^{+17.71}_{-12.90}$ & $6401.4^{+11.9}_{-10.4}$ & 51872.408 & 0.446114 \\
BD+08 2605 & 187.0092 & 7.9385 & 4XMM J122802.2+075618 & 331.774 & $2.4^{+0.5}_{-0.5}\times 10^{-14}$ & $3.1^{+0.7}_{-0.7}\times 10^{29}$ & \ldots & $6186.5^{+9.4}_{-8.0}$ & \ldots & \ldots \\
V* IT Oph & 257.3601 & -28.1145 & 5XMM J170926.4-280651 & 163.252 & $9.8^{+2.9}_{-1.9}\times 10^{-14}$ & $3.1^{+0.9}_{-0.6}\times 10^{29}$ & \ldots & $6289.0^{+32.9}_{-26.9}$ & 24648.69 & \ldots \\
V* IT Oph & 257.3601 & -28.1145 & 1eRASS J170926.1-280650 & 163.252 & $4.3^{+1.9}_{-2.0}\times 10^{-14}$ & $1.4^{+0.6}_{-0.7}\times 10^{29}$ & \ldots & $6289.0^{+32.9}_{-26.9}$ & 24648.69 & \ldots \\
V* IT Oph & 257.3601 & -28.1145 & 3eRASS J170926.3-280649 & 163.252 & $5.1^{+1.3}_{-1.2}\times 10^{-14}$ & $1.6^{+0.4}_{-0.4}\times 10^{29}$ & \ldots & $6289.0^{+32.9}_{-26.9}$ & 24648.69 & \ldots \\
VVV J174103.42-311400.13 & 265.2643 & -31.2334 & 5XMM J174103.3-311359 & 8589 & $4.4^{+2.1}_{-1.6}\times 10^{-15}$ & $3.9^{+1.8}_{-1.4}\times 10^{31}$ & $37.59^{+11.8}_{-9.05}$ & \ldots & \ldots & 0.51111$^{(f)}$  \\
V* V348 Sct & 284.4491 & -8.1516 & 5XMM J185747.6-080906 & 819.068 & $3.9^{+2.8}_{-2.5}\times 10^{-15}$ & $3.1^{+2.3}_{-1.9}\times 10^{29}$ & \ldots & $6033.1^{+19.3}_{-19.5}$ & \ldots & \ldots \\
V* HO Lac & 331.0380 & 53.0995 & 2SXPS J220408.8+530558 & 1028.807 & $5.8^{+5.6}_{-2.6}\times 10^{-14}$ & $6.8^{+9.3}_{-3.4}\times 10^{30}$ & $37.07^{+8.17}_{-6.63}$ & $6003.9^{+7.7}_{-3.0}$ & 34004.2823 & 0.5856804 \\
\hline
Gaia DR3 6023499256765485056 & 244.3289 & -33.6869 & 1eRASS & 47.789 & $\leq5.7\times 10^{-14}$ & $\leq1.6\times 10^{28}$ & $33.83^{+10.56}_{-8.18}$ & \ldots & 56938.3722 & 0.466219 \\
Gaia DR3 5977259020411716736 & 256.5115 & -35.1152 & 1eRASS & 65.2197 & $\leq4.1\times 10^{-14}$ & $\leq2.1\times 10^{28}$ & $39.13^{+17.51}_{-12.04}$ & \ldots & 56941.5342 & 0.267895 \\
Gaia DR3 2056891964413798656 & 308.0351 & 36.0249 & 2RXS & 66.4333 & $\leq1.8\times 10^{-13}$ & $\leq9.6\times 10^{28}$ & $27.47^{+8.62}_{-6.67}$ & \ldots & 57018.9076 & 0.389967 \\
HD 214059B & 338.9088 & 5.3745 & 2RXS & 74.0357 & $\leq4.7\times 10^{-13}$ & $\leq3.1\times 10^{29}$ & $53.03^{+16.69}_{-12.73}$ & \ldots & 56980.8729 & 0.68732 \\
Gaia DR3 1863189282963370240 & 310.1064 & 32.8836 & 2RXS & 74.3196 & $\leq3.2\times 10^{-13}$ & $\leq2.1\times 10^{29}$ & $45.07^{+14.05}_{-10.97}$ & \ldots & 56961.8348 & 0.59698 \\
Gaia DR3 5979726084113943168 & 256.9614 & -33.7740 & 1eRASS & 77.3102 & $\leq3.2\times 10^{-14}$ & $\leq2.3\times 10^{28}$ & $42.82^{+19.02}_{-13.32}$ & \ldots & 56941.6357 & 0.289052 \\
Gaia DR3 2058962692732476544 & 303.0868 & 36.0052 & 2RXS & 80.2974 & $\leq2.9\times 10^{-13}$ & $\leq2.2\times 10^{29}$ & $39.54^{+12.34}_{-9.51}$ & \ldots & 56961.783 & 0.53307 \\
Gaia DR3 4330920231012743424 & 249.4738 & -12.5169 & 2RXS & 80.9926 & $\leq3.7\times 10^{-13}$ & $\leq2.9\times 10^{29}$ & $43.82^{+13.66}_{-10.70}$ & \ldots & 56942.0119 & 0.58168 \\
OGLE BLG-RRLYR-13351 & 271.5689 & -27.0176 & 2RXS & 85.642 & $\leq5.7\times 10^{-13}$ & $\leq5.0\times 10^{29}$ & $38.85^{+12.19}_{-9.40}$ & \ldots & 57000.4155 & 0.525568 \\
LINEAR 11422873 & 215.7453 & -19.9926 & 1eRASS & 86.717 & $\leq2.8\times 10^{-14}$ & $\leq2.6\times 10^{28}$ & $48.54^{+21.60}_{-15.02}$ & \ldots & 54212.8061 & 0.32038 \\
OGLE BLG-RRLYR-25172 & 265.0233 & -34.2147 & 1eRASS & 94.795 & $\leq3.6\times 10^{-14}$ & $\leq3.8\times 10^{28}$ & $48.99^{+21.97}_{-15.17}$ & \ldots & 57000.1519 & 0.323389 \\
OGLE BLG-RRLYR-12138 & 270.9094 & -27.8011 & 2RXS & 95.273 & $\leq4.2\times 10^{-13}$ & $\leq4.6\times 10^{29}$ & $39.47^{+12.34}_{-9.54}$ & \ldots & 57000.2519 & 0.532522 \\
V* RR Lyr & 291.3663 & 42.7844 & 2SXPS & 250.947 & $\leq9.8\times 10^{-14}$ & $\leq7.4\times 10^{29}$ &  $42.44^{+13.33}_{-10.21}$ & $6710^{+100(h)}_{-100}$ &  56962.7295$^{(e)}$ & 0.566773$^{(e)}$ \\
V* V1402 Oph & 256.8314 & -19.7346 & Swift-XRT & 4653.3 & $\leq1.3\times 10^{-13}$ & $\leq3.3\times 10^{32}$ & $35.77^{+11.31}_{-8.69}$ & \ldots & 57619.60638$^{(g)}$ & 0.48865 \\
\hline
\end{tabular*}
\tablefoot{
(1) name of the source; (2, 3) optical position (J2000); (4) name of the X-ray counterpart or the catalogue/instrument providing the most stringent upper limits; (5) distance; (6) X-ray flux and (7) luminosity in the 0.3--10 keV band derived from the \texttt{APEC} model; (8) bolometric luminosity; (9) effective temperature; (10) date of the pulsation phase 0 (HJD$-$2400000); (11) pulsation period.

${(a)}$ For the sources without bolometric luminosity measurements, we estimated their bolometric luminosity through $L_\mathrm{bol}=4\pi R_*^2\sigma T_\mathrm{eff}^4$ with the stellar radius $R_*$ fixed at 5 solar radius, $\sigma=5.67\times10^{-5}$ erg cm$^{-2}$ K$^{-4}$ s$^{-1}$ and the measured effective temperature $T_\mathrm{eff}$ from the column (9).

${(b)}$ The Heliocentric Julian Date (HJD$_0$) and period values, except for those marked ${(c)-(g)}$, are taken from \citet{Watson2006}. For HJD$_0$ and period: 
${(c)}$ \citet{Stringer2019};
${(d)}$ \citet{Drake2013};
${(e)}$ \citet{Gaia2022};
${(f)}$ \citet{Zoccali2024}.
${(g)}$ \citet{Jayasinghe2018};

${(h)}$ The effective temperature $T_\mathrm{eff}$ is adopted from \citet{Takeda2006}.
}
}

\end{table*}

\begin{figure*}[!t]
    \centering
    \includegraphics[width=\textwidth]{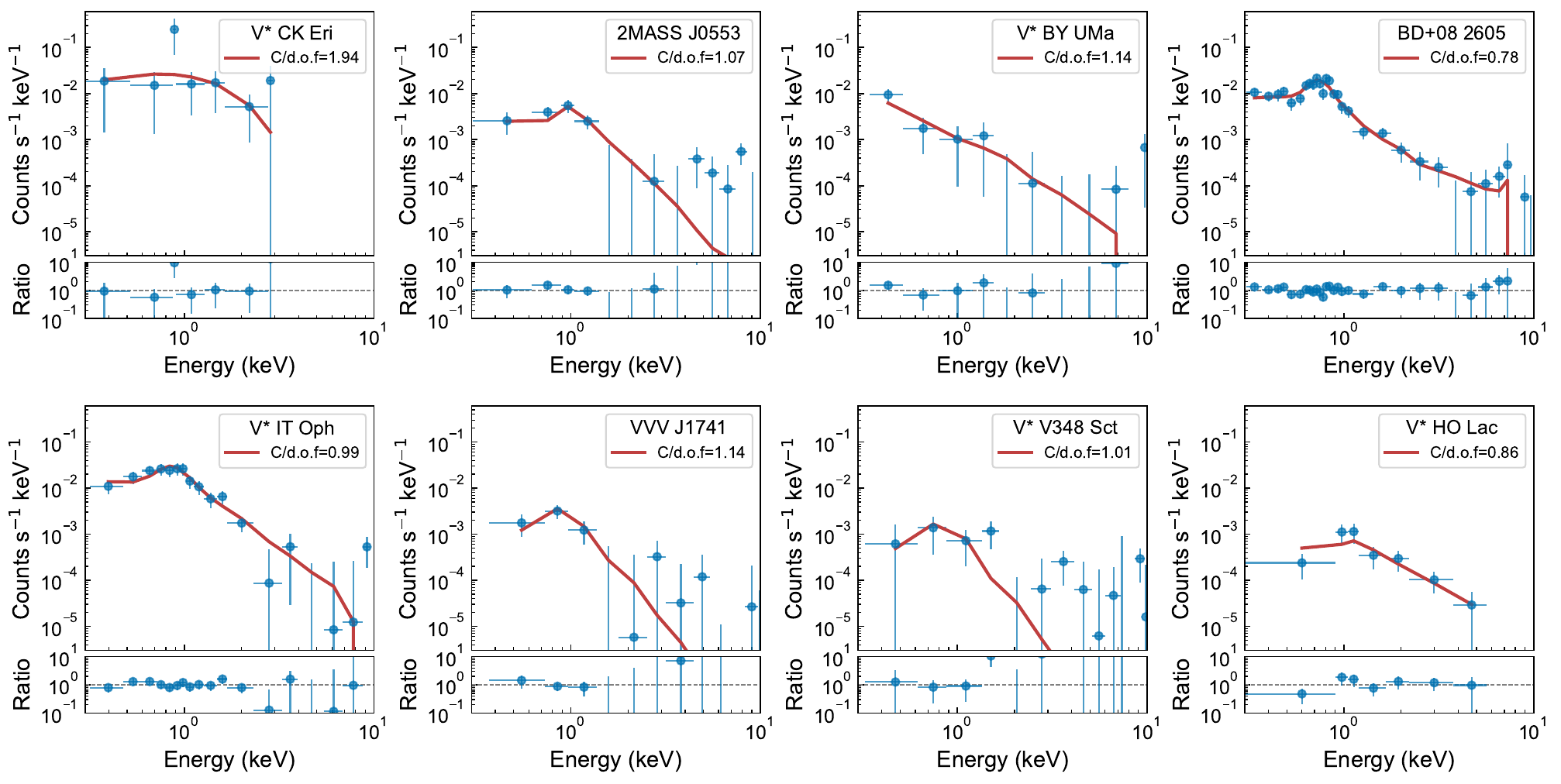}
    \caption{The X-ray spectral fitting with \texttt{APEC} models in Table \ref{tab:rr_x_fit} to RR Lyrae stars. Data points have been rebinned for visual clarity. The solid curves show the best-fit models computed from the unbinned data. }
    \label{fig_spec}
\end{figure*}

To address this question, we performed X-ray spectral fitting and considered three models. The one- or two-temperature \texttt{APEC} model represents the emission from thermal electrons in an optically thin corona powered by magnetic activity. The \texttt{Blackbody} model represents the thermal emission from the shock front. The \texttt{Power-law} model represents the inverse Compton or synchrotron emission from shock-accelerated non-thermal electrons. Eight observations of the following sources in Table~\ref{tab:rr_x_cat} have released data for spectral fitting: V* CK Eri, 2MASS J05533378-1022474 (2MASS J0553 hereafter), V* BY UMa, BD+08 2605, V* IT Oph, VVV J174103.42-311400.13 (VVV J1741 hereafter), V* V348 Sct, and V* HO Lac. For most sources, a single \texttt{APEC} model adequately describes the spectra, with $C$-stat/d.o.f. $\sim 1$ (Table~\ref{tab:rr_x_fit}). However, the eROSITA observation of V* CK Eri has too few photon counts for any of the three models to yield an acceptable fit. In addition, for V* BY UMa, BD+08 2605, and V* IT Oph, the single-\texttt{APEC} fits give $C$-stat/d.o.f. = 1.15, 0.95, and 1.24, respectively, with excess residuals above 1 keV; we therefore added a second \texttt{APEC} component for these three sources, as Figure~\ref{fig_spec} shows. Likely because of the low photon counts, the \texttt{Blackbody} and \texttt{Power-law} models also fit 2MASS J0553, VVV J1741, V* V348 Sct, and V* HO Lac comparably well, as Table~\ref{tab:rr_x_compare} shows. For V* BY UMa, the \texttt{Blackbody} or \texttt{Power-law} model is slightly preferred, but the inferred photon index ($\Gamma = 3.6$) is much softer than the typical value of 1.6--2.0 \citep{Fraschetti2023}, and the blackbody temperature (90 eV) is much higher than the effective temperature. This implies that the emission region in the \texttt{Blackbody} model is much smaller than the stellar surface. This rules out a shock front covering the entire stellar surface unless the shock front is heavily obscured. 

Therefore, the \texttt{APEC} model is physically more plausible for this source. For BD+08 2605, both the \texttt{Blackbody} and \texttt{Power-law} models are strongly rejected. For V* IT Oph, the \texttt{Blackbody} and \texttt{APEC} models are comparable, while the \texttt{Power-law} model is also strongly rejected. Overall, the \texttt{APEC} model is generally preferred, and we find no conclusive evidence for non-thermal emission. These good fits also indicate the absence of strong neutral hydrogen absorption in this sample. Based on the model comparison, we adopted the single \texttt{APEC} model with a temperature of $10^7\ \mathrm{K}$ to estimate the fluxes for the remaining catalogue-released data and upper limits, as Table \ref{tab:rr_x_cat} shows. These X-ray flux estimates allow us to further investigate the physical origin of the X-ray emission from RR Lyrae stars. 

\begin{table*}[t]
\centering
{\footnotesize
\renewcommand{\arraystretch}{1.15}
\setlength{\tabcolsep}{2.5pt}
\caption{Best-fit spectral parameters for each X-ray observation of RR Lyrae stars}
\label{tab:rr_x_fit}
\begin{tabular*}{\textwidth}{lll|ccccccc}
\hline\hline
RR Lyrae candidate & Instrument & OBS ID & \multicolumn{7}{c}{\texttt{cflux}$\times$(\texttt{APEC}+\texttt{APEC})} \\
\cline{4-10}
& & & {$T_1$} & {$T_2$} & {norm$_2$} & {$F_{\rm X}$} & {$C$-stat/d.o.f} & {AIC} & {BIC} \\
& & & keV & keV & & erg cm$^{-2}$ s$^{-1}$ & & & \\
(1) & (2) & (3) & (4) & (5) & (6) & (7) & (8) & (9) & (10)\\
\hline
V* CK Eri & eROSITA & 102914700194 & $\geq2.5$ & \ldots & \ldots & $2.7^{+1.8}_{-2.2}\times 10^{-13}$ & 21.35/11 & 25.35 &	26.48  \\
2MASS J05533378-1022474 & XMM-Newton & 0800190101 & $1.4^{+10.4}_{-0.4}$ & \ldots & \ldots & $0.8^{+1.4}_{-0.3}\times 10^{-14}$ & 102.40/96 & 106.40 &	111.57  \\
V* BY UMa & XMM-Newton & 0204651201 & $0.08^{+0.11}_{-0.05}$ & $5.0^{+\mathrm{NC}}_{-2.9}$ & $0.158^{+4.049}_{-0.156}$ & $3.5^{+8.0}_{-2.5}\times 10^{-14}$ & 54.59/48 & 62.59 & 70.39  \\
BD+08  2605 & XMM-Newton & 0722670101 & $13.7^{+\mathrm{NC}}_{-10.3}$ & $0.35^{+0.04}_{-0.03}$ & $1.2^{+0.8}_{-0.6}$ & $2.4^{+0.5}_{-0.5}\times 10^{-14}$ & 98.83/126 & 106.83 & 118.30 \\
V* IT Oph & XMM-Newton & 0206990401 & $0.8^{+0.2}_{-0.2}$ & $2.5^{+5.6}_{-1.8}$ & $2.6^{+3.1}_{-1.4}$ & $9.8^{+2.9}_{-1.9}\times 10^{-14}$ & 64.43/65 & 72.43 & 81.37  \\
VVV J174103.42-311400.13 & XMM-Newton & 0886020201 & $1.0^{+0.2}_{-0.3}$ & \ldots & \ldots & $4.4^{+2.1}_{-1.6}\times 10^{-15}$ & 95.79/84 & 99.79 & 104.70 \\
V* V348 Sct & XMM-Newton & 0853210101 & $0.8^{+0.3}_{-0.4}$ & \ldots & \ldots & $3.9^{+2.8}_{-2.5}\times 10^{-15}$ & 89.87/89 & 93.87 & 98.89  \\
V* HO Lac & Swift-XRT & 00333427000 & $4.4^{+\mathrm{NC}}_{-2.9}$ & \ldots & \ldots & $5.8^{+5.6}_{-2.6}\times 10^{-14}$ & 25.68/30 & 29.68 &	32.61  \\
\hline
\end{tabular*}}
\tablefoot{(1) name of the source, (2) X-ray instrument, (3) observation ID or UID, (4) temperature of the first \texttt{APEC} model, (5) temperature and (6) normalisation of the second \texttt{APEC} model, (7) best-fit flux in 0.3--10 keV, (8) $C$-statistic/number of degrees of freedom, (9) AIC value and (10) BIC value of the \texttt{cflux}$\times$(\texttt{APEC}+\texttt{APEC}) model. NC: not constrained.}
\end{table*}

\begin{table*}[t]
\centering
{\scriptsize
\renewcommand{\arraystretch}{1.15}
\setlength{\tabcolsep}{2.5pt}
\caption{Model comparison for each X-ray observation of RR Lyrae stars}
\label{tab:rr_x_compare}
\begin{tabular*}{\textwidth}{lll|ccccc|ccccc}
\hline\hline
RR Lyrae candidate & Instrument & OBS ID & \multicolumn{5}{c|}{\texttt{cflux}$\times$\texttt{Blackbody}} & 
\multicolumn{5}{c}{\texttt{cflux}$\times$\texttt{Power-law}} \\
\cline{4-8}\cline{9-13}
& & & $T_1$ & $F_{\rm X}$ & $C$-stat/d.o.f & $\Delta$AIC  & $\Delta$BIC & $\Gamma$ & $F_{\rm X}$ &  $C$-stat/d.o.f & $\Delta$AIC & $\Delta$BIC \\
& & & keV & erg cm$^{-2}$ s$^{-1}$ & & & & & erg cm$^{-2}$ s$^{-1}$ & & & \\
(1) & (2) & (3) & (4) & (5) & (6) & (7) & (8) & (9) & (10) & (11) & (12) & (13)\\
\hline
V* CK Eri & eROSITA & 102914700194 & $0.5^{+\mathrm{NC}}_{-0.2}$ & $1.2^{+91.5}_{-0.4}\times 10^{-13}$ & 22.60/11 & -1.25 & -1.25 & $0.7^{+1.2}_{-1.4}$ & $0.6^{+4.3}_{-0.5}\times 10^{-12}$ & 20.84/11 & 0.51 & 0.51 \\
2MASS J05533378-1022474 & XMM-Newton & 0800190101 & $0.3^{+0.1}_{-0.1}$ &  $7.1^{+2.8}_{-2.2}\times 10^{-15}$ & 104.55/96 & -2.15 & -2.15 & $1.6^{+0.5}_{-0.5}$ & $1.9^{+1.3}_{-0.8}\times 10^{-14}$ & 104.69/96 & -2.29 & -2.29 \\
V* BY UMa & XMM-Newton & 0204651201 & $0.09^{+0.08}_{-0.04}$ & $1.6^{+1.1}_{-0.8}\times 10^{-14}$ & 53.67/50 & 4.92 & 8.82 & $3.6^{+2.9}_{-1.5}$ & $2.0^{+1.5}_{-0.4}\times 10^{-14}$ & 53.00/50 & 5.59 & 9.49 \\
BD+08  2605 & XMM-Newton & 0722670101 & $0.19^{+0.02}_{-0.01}$ & $1.6^{+0.1}_{-0.2}\times 10^{-14}$ & 146.54/128 & -43.71 & -37.97 & $2.3^{+0.2}_{-0.1}$ & $2.5^{+0.4}_{-0.3}\times 10^{-14}$ & 193.17/128 & -90.34 & -84.60  \\
V* IT Oph & XMM-Newton & 0206990401 & $0.27^{+0.03}_{-0.03}$ & $7.7^{+1.2}_{-1.1}\times 10^{-14}$ & 68.88/67 & -0.45 & 4.02 & $2.0^{+0.2}_{-0.2}$ & $1.3^{+0.3}_{-0.2}\times 10^{-13}$ & 92.98/67 & -24.55 & -20.08 \\
VVV J174103.42-311400.13 & XMM-Newton & 0886020201 & $0.3^{+0.1}_{-0.1}$ & $5.5^{+3.2}_{-2.1}\times 10^{-15}$ & 97.95/84 & -2.16 & -2.16 & $1.7^{+0.7}_{-0.6}$ & $1.3^{+1.1}_{-0.7}\times 10^{-14}$ & 100.90/84 & -5.11 & -5.11 \\
V* V348 Sct & XMM-Newton & 0853210101 & $0.3^{+2.9}_{-0.1}$ & $0.5^{+3.8}_{-0.3}\times 10^{-14}$ & 90.35/89 & -0.48 & -0.48 & $1.2^{+1.4}_{-1.1}$ & $2.2^{+3.2}_{-1.7}\times 10^{-14}$ & 88.92/89 & 0.95 & 0.95 \\
V* HO Lac & Swift-XRT & 00333427000 & $0.5^{+0.2}_{-0.1}$ & $4.2^{+2.1}_{-1.4}\times 10^{-14}$ & 22.29/30 & 3.39 & 3.39 & $1.3^{+0.5}_{-0.5}$ & $8.8^{+5.7}_{-3.5}\times 10^{-14}$ & 26.99/30 & -1.31 & -1.31 \\
\hline
\end{tabular*}}
\tablefoot{(1) name of the source; (2) X-ray instrument; (3) observation ID or UID; for the \texttt{cflux}$\times$\texttt{Blackbody} model: (4) temperature, (5) best-fit flux in 0.3--10 keV, (6) $C$-statistic/d.o.f., (7) AIC difference, and (8) BIC difference; for the \texttt{cflux}$\times$\texttt{Power-law} model: (9) photon index, (10) best-fit flux in 0.3--10 keV, (11) $C$-statistic/d.o.f., (12) AIC difference, and (13) BIC difference. NC: not constrained.}
\end{table*}

\begin{figure*}[!t]
    \centering
    \includegraphics[width=\textwidth]{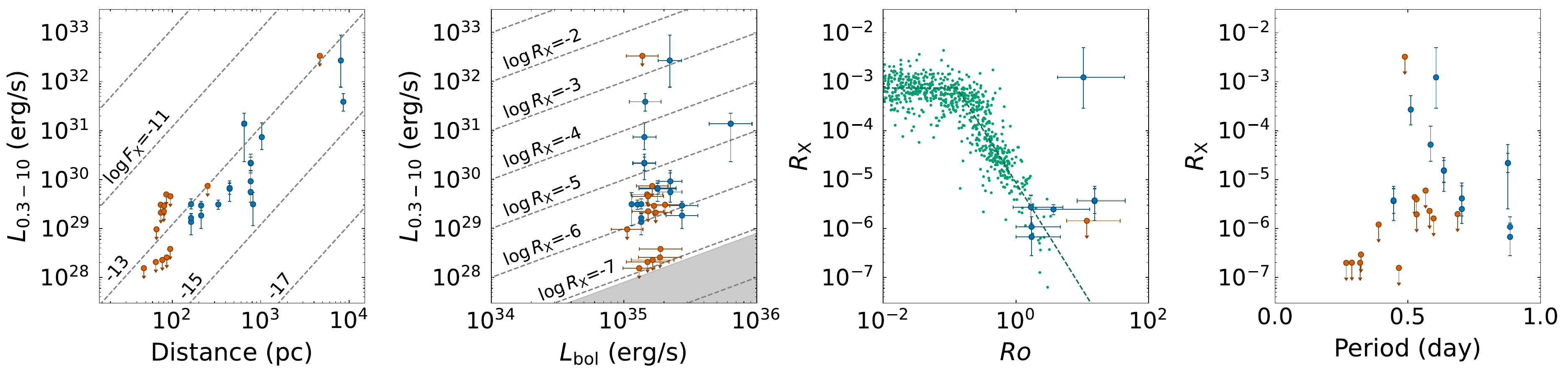}
    \caption{From left to right: the 0.3--10 keV luminosity of RR Lyrae stars as a function of distance and bolometric luminosity, and the luminosity ratio $R_\mathrm{X}$ as a function of pulsation period and Rossby number. The upper limits on the X-ray flux listed in Table \ref{tab:rr_x_cat} are marked in red. The grey shading marks the region below the luminosity ratio $R_\mathrm{X}=8\times10^{-8}$ predicted by the pure shock model \citep[][]{Andrievskii1993}. Data for stars from \citet{Wright2011} are shown in green.}
    \label{fig_lox}
\end{figure*}

\begin{table*}[t]
\centering
\caption{Estimated colour indices, convective
turnover times, and Rossby numbers of the RR Lyrae stars.}
\label{tab:rr_Ro}

\footnotesize
\setlength{\tabcolsep}{3.5pt}
\renewcommand{\arraystretch}{1.2}

\begin{tabular}[\textwidth]{lccccccc}
\hline\hline
RR Lyrae candidate
& $B$
& $V$
& $E(B-V)$
& $(B-V)_{\rm adopt}$
& $x_{B-V}$
& $\tau$
& Ro \\
& mag
& mag
& mag
& mag
&
& d
& \\
(1) & (2) & (3) & (4) & (5) & (6) & (7) & (8) \\
\hline
{[DCT2018] F20a 21004}$^{(a)}$
& $18.0067\pm0.0159$
& $16.8624\pm0.0140$
& $0.44426$
& $0.7000\pm0.0212$
& $0.3000\pm0.0212$
& $14.82^{+1.12}_{-1.17}$
& $1.72^{+2.95}_{-0.72}$ \\

V* BY UMa$^{(b)}$
& $15.965\pm0.018$
& $15.516\pm0.036$
& \ldots
& $0.449\pm0.040$
& $0.551\pm0.040$
& $2.44^{+1.31}_{-0.95}$
& $10.42^{+32.36}_{-6.19}$ \\

V* V371 Cen$^{(a)}$
& $14.4658\pm0.0085$
& $13.9293\pm0.0073$
& $0.1193$
& $0.4172\pm0.0112$
& $0.5828\pm0.0112$
& $1.660^{+0.251}_{-0.226}$
& $15.33^{+29.04}_{-7.01}$ \\

BD+08 2605$^{(c)}$
& $10.17\pm0.03$
& $9.61\pm0.03$
& \ldots
& $0.560\pm0.042$
& $0.440\pm0.042$
& $6.92^{+2.31}_{-2.03}$
& $3.68^{+9.31}_{-1.95}$ \\

V* V348 Sct$^{(b)}$
& $14.073\pm0.025$
& $13.367\pm0.039$
& \ldots
& $0.706\pm0.046$
& $0.294\pm0.046$
& $15.14^{+2.30}_{-2.59}$
& $1.68^{+3.39}_{-0.77}$ \\

V* RR Lyr$^{(d)}$
& $8.316\pm0.015$ 
& $7.874\pm0.012$ 
& $0.003$ 
& $0.439\pm0.020$ 
& $0.561\pm0.020$ 
& $2.17^{+0.55}_{-0.46}$ 
& $11.71^{+25.51}_{-5.86}$ \\
\hline
\end{tabular}

\tablefoot{(1) name of the source; (2) B-band and (3) V-band magnitudes; (4) colour excess; (5) adopted colour indices; (6) $x_{B-V}=1-(B-V)_{\rm adopt}$; (7) convective turnover time and (8) Rossby number.

${(a)}$ Photometry from the KMTNet Synoptic Survey of Southern Sky (KS4) DR1 \citep{Chang2026}.

${(b)}$ Photometry from the AAVSO Photometric All-Sky Survey (APASS) DR9 \citep{Henden2015}.

${(c)}$ Photometry from \citet{Hog2000}.

${(d)}$ Tycho photometry from \citet{Ammons2006}, originally obtained from the Hipparcos/Tycho catalogues. The $B_T$ and $V_T$ magnitudes were converted to the Johnson system using the colour-dependent interpolation prescribed by \citet{ESA1997}. 
}
\end{table*}

\begin{figure}[!t]
    \centering
    \includegraphics[width=1.05\columnwidth, trim=90 300 60 230, clip]{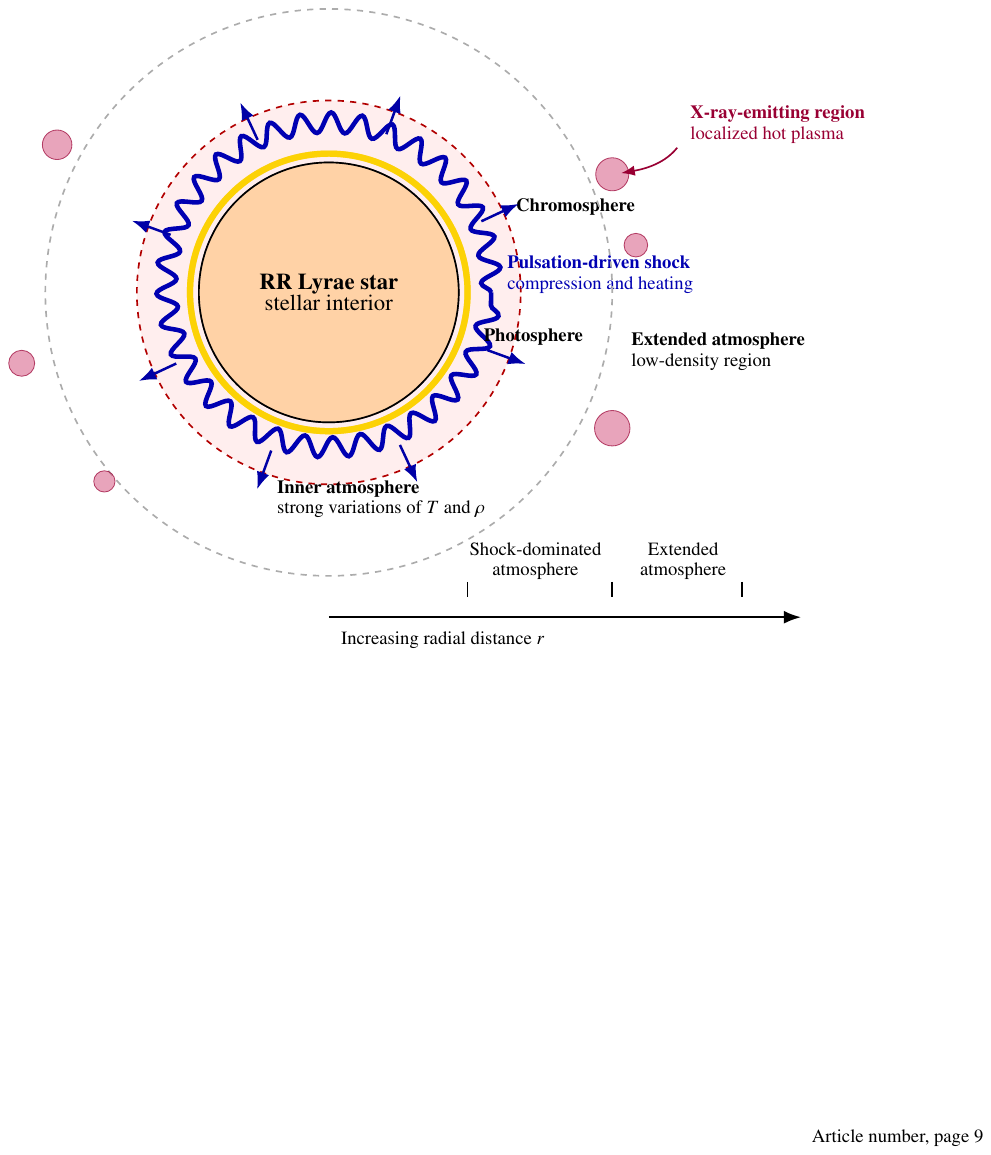}
    \caption{Schematic illustration of X-rays from RR Lyrae stars.}
    \label{fig_x}
\end{figure}

The X-ray detections of RR Lyrae stars follow a power-law distance distribution, as expected for a flux-limited sample, supporting their identification as genuine counterparts rather than spurious matches (first panel of Figure \ref{fig_lox}). The X-ray-to-bolometric luminosity ratio, $R_{\mathrm{X}} = L_{\mathrm{X}}/L_{\mathrm{bol}}$, ranges from $\sim 10^{-7}$ to $10^{-3}$ across the sample (second panel), far exceeding the typical level $R_{\mathrm{X, shock}}=8\times10^{-8}$ predicted by the pure shock model \citep{Andrievskii1993} and suggesting a magnetic origin for the observed X-ray emissions. To test whether this high-energy emission is governed by rotationally driven dynamo action, we examine the Rossby number, defined as the ratio of the stellar rotation period to the convective turnover time, $\mathrm{Ro} = P_{\mathrm{rot}}/\tau_{\mathrm{conv}}$. Because RR Lyrae stars are evolved horizontal-branch stars that have expanded ($R \approx 5\,R_\odot$) and spun down to low rotational velocities ($U_{\mathrm{rot}} \approx 4\text{--}16\,\mathrm{km\,s^{-1}}$; \citealt{Preston2019}), their rotation periods are relatively long ($P_{\mathrm{rot}} \sim 25\,\mathrm{d}$). Together with moderate convective envelope turnover times (1--15 d) , this yields characteristic Rossby numbers lying in the range of $\mathrm{Ro} \sim 1\text{--}100$, as Table \ref{tab:rr_Ro} shows. In this regime, classical $\alpha\Omega$ dynamos operate with low efficiency, which naturally accounts for the moderately low quiescent emission observed in most sources. Crucially, the majority of our sample does not significantly deviate from the empirical $R_{\mathrm{X}}\text{--}\mathrm{Ro}$ relation established for the main-sequence stars \citep{Wright2011}, as the third panel shows. Although V* BY UMa lies above this relation, likely reflecting a transient flaring state rather than steady emission, the overall consistency of the sample demonstrates that pulsation-associated hydrodynamic shocks do not produce a significant excess in the observed X-ray luminosities. This reinforces that coronal magnetic activity remains the principal driver of the high-energy emission in these stars. Finally, no significant correlation is found between \(R_\mathrm{X}\) and pulsation period (last panel). 

Considering the non-thermal gamma-ray emission from many shock-powered phenomena, we further searched for associations between the unclassified 4FGL sources and SIMBAD-recorded RR Lyrae stars. However, none of them is clearly associated with an RR Lyrae star. V* V1402 Oph is spatially consistent with 1RXS J170721.9-194427 and 4FGL J1707.1-1931. Another two radio sources NVSS J170722-194428 and NVSS J170658-193151/PMN J1706-1932 (likely a blazar) are also spatially consistent with 4FGL J1707.1-1931. Therefore, we applied for a Swift-XRT observation (ID: 03000277001, PI: Mingjun Liu) to clarify their connections and performed multi-wavelength analysis following our previous work \citep{Liu2025}. XRT detected this X-ray source and showed that it is associated with Gaia DR3 4128409121417044096 ($z=0.180627$) and NVSS J170722-194428 rather than with this RR Lyrae star. Multi-wavelength features indicate that 1RXS J170721.9-194427/Gaia DR3 4128409121417044096/NVSS J170722-194428 is also a blazar. Therefore, 4FGL J1707.1-1931 is more likely associated with these two blazars. For the X-rays of V* V1402 Oph, we extracted the background from a region symmetric to the optical position of V* V1402 Oph about Gaia DR3 4128409121417044096, with both regions having a radius of $20^{\prime\prime}$. However, we found that the signal-to-noise ratio of V* V1402 Oph is only 1.5, with an upper limit on the count rate of $5.9\times10^{-3}$ counts s$^{-1}$. Assuming an \texttt{APEC} model with a temperature of $10^7$ K, we estimated the upper limit on the 0.3--10 keV flux at $1.3\times10^{-13}$ erg cm$^{-2}$ s$^{-1}$. As for the GeV emission, we analysed the Fermi-LAT data using \texttt{Fermitools} and obtained a TS value of 0.17 for V* V1402 Oph. We loosely constrained the 0.1--10 GeV upper limit on the count rate to $2.7\times10^{-8}$ photons cm$^{-2}$ s$^{-1}$, corresponding to a 0.1--10 GeV flux $\leq2.0\times10^{-11}$ erg cm$^{-2}$ s$^{-1}$, assuming a power-law spectrum with a photon index of 2. Further very-high-energy observations of nearby RR Lyrae stars are still needed to measure the non-thermal electron fraction in their atmospheres.

In summary, the adequate description by the \texttt{APEC} model, the $R_\mathrm{X}$ values exceeding the shock-model prediction, and the normal $R_{\mathrm{X}}\text{--}\mathrm{Ro}$ relation all support that the X-ray emission of RR Lyrae stars is still powered by magnetic activity, with the emission from shock-heated non-thermal electrons remaining subdominant. The lack of absorption further implies that the X-ray emission originates from the outer stellar atmosphere rather than from an embedded shock-heated region. Taken together, our MHD simulations show that magnetic reconnection has only a weak effect on the hydrodynamic structure near the stellar surface, while the observations indicate that shocks contribute little to the X-ray emission; this suggests that the X-rays most likely arise from sporadic magnetic activity in the upper stellar atmosphere, with shocks mainly acting near the stellar surface, as shown in Figure~\ref{fig_x}.

\section{Conclusions}
\label{sec:conclusions}

In this work, we revealed the negligible association between shock and magnetic reconnection in the pulsating atmosphere of RR Lyrae stars and the corresponding observational appearance. To investigate the global MHD supersonic turbulence evolution, we performed MHD simulations supplemented by a Smagorinsky-type zero-equation turbulence model on the atmospheric region extending from the photosphere outward. Multiple outward-propagating shocks and several localised hot spots ($\geq10^6$ K) embedded within a dense cool gas were resolved in simulations. When the magnetic-reconnection prescription is removed, similar structures still exist, favouring a shock origin of these hot spots rather than magnetic reconnection. Meanwhile, the magnetic field discontinuity across the shock front is much weaker than the temperature jump. No strong shear appears in the pulsating atmosphere, leading to the low dynamo efficiency and the absence of shock-induced magnetic amplification.
The high plasma beta further indicates that gas pressure dominates the atmospheric dynamics, while the energetic coupling of shocks with the magnetic field and potential reconnection-associated heating remains weak.

We cross-matched substantial X-ray catalogues and found 18 X-ray counterparts associated with 11 RR Lyrae stars. All of their X-ray spectra can be well fitted by one or two \texttt{APEC} models, with no evidence of non-thermal emission or strong absorption. Their luminosity ratio $R_\mathrm{X}=L_\mathrm{X}/L_\mathrm{bol}$ spans at least from $10^{-7}$ to $0.001$, exceeding the value predicted by the pure shock model. The $R_{\mathrm{X}}\text{--}\mathrm{Ro}$ relation remains consistent with that of main-sequence stars. These results favour an X-ray emission zone in the outer stellar atmosphere, lacking shock-accelerated relativistic electrons, whereas shocks mainly heat the inner region. Overall, the X-rays from many RR Lyrae stars are hardly associated with shocks.

Taken together, the simulations and observations suggest that pulsation-associated shocks do not establish an energetically efficient global coupling with magnetic reconnection, and that the observed X-ray emission is unlikely to be predominantly powered by shock heating.

\begin{acknowledgements}
    We thank the anonymous referee for the helpful suggestions that improved this paper. Mingjun Liu is supported by the Postdoctoral Fellowship Program of CPSF under Grant Number GZB20260767. We thank Runduo Liang and Chichuan Jin for valuable discussions regarding 1RXS J170721.9-194427.
    This research has made use of data obtained from the 5XMM serendipitous source catalogue compiled by the XMM-Newton Survey Science Centre, the XMM2ATHENA project and in collaboration with the XMM-Newton SOC. 
    This work made use of data supplied by the UK Swift Science Data Centre at the University of Leicester.
    This work is based on data from eROSITA, the soft X-ray instrument aboard SRG, a joint Russian-German science mission supported by the Russian Space Agency (Roskosmos), in the interests of the Russian Academy of Sciences represented by its Space Research Institute (IKI), and the Deutsches Zentrum für Luft- und Raumfahrt (DLR). The SRG spacecraft was built by Lavochkin Association (NPOL) and its subcontractors, and is operated by NPOL with support from the Max Planck Institute for Extraterrestrial Physics (MPE). The development and construction of the eROSITA X-ray instrument was led by MPE, with contributions from the Dr. Karl Remeis Observatory Bamberg \& ECAP (FAU Erlangen-Nuernberg), the University of Hamburg Observatory, the Leibniz Institute for Astrophysics Potsdam (AIP), and the Institute for Astronomy and Astrophysics of the University of Tübingen, with the support of DLR and the Max Planck Society. The Argelander Institute for Astronomy of the University of Bonn and the Ludwig Maximilians Universität Munich also participated in the science preparation for eROSITA.
\end{acknowledgements}

\bibliographystyle{aa}
\bibliography{a_bib}

\end{document}